\documentclass[pre,amsmath,aps,showpacs,twocolumn,superscriptaddress]{revtex4}

\usepackage{graphicx,xspace}
\usepackage{dcolumn}
\usepackage{bm}
\usepackage[english]{babel}
\usepackage[utf8x]{inputenc}
\usepackage[T1]{fontenc}
\usepackage{mathptmx}
\usepackage{float}
\usepackage{amsmath,amsfonts,amssymb,amsbsy,eucal,dsfont}
\usepackage[normalem]{ulem}
\usepackage[dvipsnames]{xcolor}
\usepackage{footnote}
\usepackage{mathtools}
\usepackage{comment} 
\usepackage{bbold} 
\usepackage{chemfig}
\usepackage{microtype}
\usepackage[colorlinks=true, linkcolor=blue, citecolor=blue, urlcolor=blue]{hyperref}
\usepackage{xr-hyper}

\usepackage[textsize = small]{todonotes}

\begin{document}

\title{Impact of reverse coarse-graining on $^1$H-NMR relaxation rates: \\ Insights from a united-atom model of propane}

\author{Simon Gravelle$^*$}
\affiliation{Univ. Grenoble Alpes, CNRS, LIPhy, 38000 Grenoble, France}
\affiliation{Institute for Computational Physics, University of Stuttgart, 70569 Stuttgart, Germany}
\email{simon.gravelle@cnrs.fr}

\author{David Beyer}
\affiliation{Institute for Computational Physics, University of Stuttgart, 70569 Stuttgart, Germany}
\affiliation{Present Address: Department of Theoretical and Computational Biophysics, Max Planck Institute for Multidisciplinary Sciences, D-37077 Göttingen, Germany}

\author{Mariano Brito}
\affiliation{Institute for Computational Physics, University of Stuttgart, 70569 Stuttgart, Germany}

\author{Alexander Schlaich}
\affiliation{Stuttgart Center for Simulation Science (SC SimTech), University of Stuttgart, 70569 Stuttgart, Germany}
\affiliation{Institute for Computational Physics, University of Stuttgart, 70569 Stuttgart, Germany}
\affiliation{Institute for Physics of Functional Materials, Hamburg University of Technology, 21073 Hamburg, Germany}

\author{Christian Holm}
\affiliation{Institute for Computational Physics, University of Stuttgart, 70569 Stuttgart, Germany}

\begin{abstract}
\noindent The $^1$H-NMR relaxation rates of molecular systems can be computed
from all-atom molecular dynamics simulations, providing essential support for
experimental measurements. In a previous publication, we showed that these
rates can also be obtained from coarse-grained simulations,
provided that the positions of the spin carriers are reconstructed before the calculation.
However, reconstructed trajectories often exhibit limitations, such as
the omission of high-frequency motions and modified interatomic distances, whose
impact on NMR observables remains poorly quantified.
Here, we address this gap by applying an analytical reverse coarse-graining
scheme based on the equilibrium configuration of a single propane molecule to
reconstruct atomistic details from a united-atom model. The resulting NMR
relaxation rates are compared to a reference all-atom model, and the signal
is decomposed into intra- and intermolecular contributions to isolate
reconstruction effects. We find that the error in the total $R_1$ induced by reverse coarse-graining is
at most a few percent for the propane systems considered here, owing to a partial
cancellation between intra- and intermolecular contributions; the individual
components deviate more strongly, up to $\sim 15\,\%$ for the intramolecular
contribution at 100\,K.
This error arises from two combined effects: changes in typical
interatomic distances due to the reconstructed structure, and slight shifts
in the characteristic correlation times of the molecular dynamics.
Our findings suggest that reverse coarse-graining provides a reliable route to NMR relaxation rates for small molecules
and motivate future work on larger, more complex systems where reconstruction
errors are expected to increase.
\end{abstract}

\maketitle 

\section{Introduction}

\noindent Soft matter systems, such as polymers, gels, liquid crystals and biological tissues, are 
characterized by flexible molecular structures whose dynamics span
multiple time and length scales~\cite{degennes92a, hansen13a, doi13a}. 
Understanding the dynamics of soft materials is essential for applications in
materials science, chemical engineering, biology, and
medicine, because molecular motion directly influences mechanical, chemical, and
biological properties of these materials~\cite{nagel17a}.
A range of experimental techniques allows to probe the dynamics of soft matter, including
Quasi-Elastic Neutron Scattering (QENS)~\cite{sakai2009quasielastic},
Dynamic Light Scattering (DLS)~\cite{stetefeld2016dynamic}, 
Förster Resonance Energy Transfer (FRET)~\cite{schuler2016single, nettels2024single},
time-resolved X-ray scattering~\cite{cho2021time} and Nuclear Magnetic
Resonance Dispersion (NMRD). NMRD stands out for its ability to probe molecular
motion across a uniquely wide frequency range, ranging from fast local rotations to slow
collective diffusion. This makes NMRD particularly suited for studying segmental motion,
chain relaxation, and diffusion in hydrated polymers, hydrogels, proteins,
and other biomolecules~\cite{gore89a, watson97a, kimmich02a, kimmich04b, rovo20a}.

Molecular dynamics (MD) simulations provide another route to
accessing dynamics of soft matter at atomistic resolution; they play a central role in
the theoretical exploration of diverse systems, including molecular liquids, synthetic polymers, liquid
crystals, amphiphiles, and proteins~\cite{frenkel02b, allen17a}. When combined
with experimental techniques such as QENS, FRET, and NMRD, all-atom (AA) MD
simulations offer valuable insights into the structural, mechanical, and
dynamical properties of these complex systems~\cite{calero15a, galarneau16a,
singer17a, becher21a, galvanetto2023extreme, gravelle23a}. However, despite
impressive advances in simulation methodology and computer
hardware~\cite{shaw2010atomic, shaw2021anton}, AA models remain severely limited in
accessible system size and simulation time. Processes such as the glass
transition, polymer dynamics in dense melts and biomolecular condensates, and phase segregation in
block copolymers occur on timescales that are often beyond the reach of AA
simulations~\cite{han94a, barrat10a, kosovan13a, murat99a, morita06a,
zhang07e}. This limitation has motivated the development of coarse-grained (CG)
modeling approaches that extend accessible length and time scales.
CG and united-atoms (UA) simulations allow for a higher computational efficiency at the cost of atomistic accuracy. 
In particular, by reducing the number of degrees of freedom and describing the effective interaction between CG sites using simplified interaction potentials, CG models allow for larger integration timesteps, making it possible to access time and length scales far beyond the
reach of AA models. Many different systematic and phenomenological CG strategies have been developed
and applied to both synthetic and biological macromolecules, such as neutral
polymers~\cite{grest86a, chen06b}, polyelectrolytes~\cite{stevens93a,
winkler98a}, DNA~\cite{ouldridge11a, weik16a}, and proteins~\cite{bereau09a,
dignon2018sequence}.

\begin{figure*}
\centering
\includegraphics[width=0.8\textwidth]{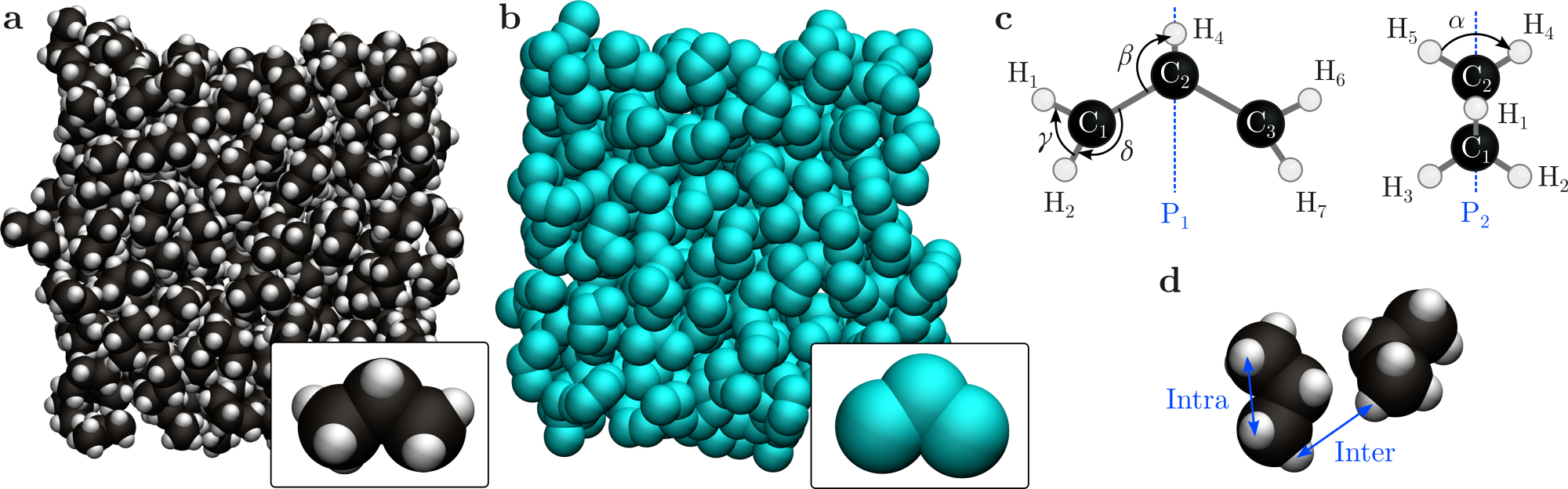}
\caption{
a)~Snapshot from the all-atom (AA) simulation of the propane fluid. Carbon 
atoms are shown in dark, while hydrogen atoms are shown in white~\cite{humphrey96a}.
The inset displays a single propane molecule (C$_3$H$_8$).
b)~Snapshot from the united-atom (UA) simulation of the propane fluid. The inset
illustrates a single molecule consisting of three beads. 
c)~Schematic of the propane molecule, showing eight hydrogen atoms 
($\mathrm{H}_1$ to $\mathrm{H}_8$) and three carbon atoms ($\mathrm{C}_1$
to $\mathrm{C}_3$). The vertical dashed lines indicate the two symmetry planes,
$\mathrm{P}_1$ and $\mathrm{P}_2$. Angles $\alpha$, $\beta$, $\gamma$, and $\delta$ are
also indicated.
d)~Illustration of two propane molecules, highlighting both intramolecular
and intermolecular dipole-dipole interactions.
}
\label{Fig:figure}
\end{figure*}

In a recent article, we demonstrated that CG models can accurately predict
$^1$H-NMR relaxation rates for a model polymer, provided that the positions of
the spin carriers are reconstructed prior to the NMR calculation~\cite{gravelle22b}
using reverse coarse-graining techniques~\cite{rzepiela10a}. 
This procedure, which places atoms at positions corresponding to the equilibrium
molecular geometry defined by the force-field bond lengths and angles, can be performed
analytically for simple molecules.
For more complex molecules, reverse coarse-graining can be performed using a range of numerical methods, including machine learning approaches~\cite{rzepiela11a, an20a, li20a}. However, reconstructed
trajectories are inherently imperfect: high-frequency motions are suppressed
and interatomic distances are modified, both of which can affect NMR observables.
The magnitude of these errors, and their impact on NMR relaxation rate calculations,
remains poorly quantified, and systematic numerical studies are needed to investigate
how trajectory reconstruction influences NMR measurements.

In this article, we systematically address the accuracy of NMR relaxation rates
obtained from CG simulations, using liquid propane as a model system by
comparing all-atom (AA) and united-atom (UA) simulations
(Fig.~\ref{Fig:figure}a,b), with the aim of isolating the impact of
reverse coarse-graining from that of coarse-graining itself. Propane
(C$_3$H$_8$) is chosen as a model molecule; its non-linear
geometry allows hydrogen positions to be analytically determined from carbon
positions without orientational ambiguity, which affects the  simpler alkanes
methane and ethane. Atomic details are reconstructed a posteriori from the UA
trajectories, the resulting NMR relaxation rates are decomposed into
intra- and intermolecular contributions, and then further separated into structural
and dynamical components. This approach quantifies how, and to what
extent, reverse coarse-graining modifies NMR observables across the full
accessible frequency range.

\section{Methods}

\subsection*{AA molecular dynamics}

\noindent All-atom (AA) molecular dynamics simulations of liquid propane were
performed using the GROMACS package~\cite{abraham15a} for temperatures ranging
from $T = 100\,\text{K}$ to $T = 300\,\text{K}$. Each system comprised 200 propane molecules
(C$_3$H$_8$, see Fig.\,\ref{Fig:figure}\,a). Molecular topologies were obtained from the automated force
field topology builder (ATB)~\cite{malde11a}, and interactions were described
by the GROMOS 54A7 force field~\cite{schmid11a} with a 1.0\,nm Lennard-Jones
cutoff. Long-range electrostatic interactions were handled using the Smooth
Particle Mesh Ewald (SPME) method~\cite{essmann95a}, and the integration
timestep was set to 1\,fs.

Each system was first equilibrated for 1\,ns in the $NPT$ ensemble at the
target temperature $T$ using the canonical sampling through velocity rescaling
(CSVR) thermostat~\cite{bussi07a} (time constant 0.2\,ps) and a pressure of
$p = 250$\,bar using the stochastic cell-rescaling barostat~\cite{bernetti2020pressure}
(time constant 1\,ps). Production runs for the NMR relaxation analysis were
then carried out in the $NVT$ ensemble.
Simulation times were adapted to each
temperature to ensure sampling over $\gtrsim 250 \times \tau_\text{T}$, where
$\tau_\text{T}$ is a characteristic decorrelation time (see Eq.~\eqref{eq:tau}),
ranging from 25~ns at 100~K down to 210~ps at 300~K
(Table~\ref{tab:durations}).
Trajectories were saved at a frequency also
adapted per temperature. For the MSD and RDF analysis only, all temperatures
were instead run for 25\,ns in the $NPT$ ensemble, with trajectories saved
every 1\,ps. The system size (200 molecules, box size $L \approx 5.3$--$6.0$\,nm)
was chosen as a practical compromise between statistics and computational cost.
Finite-size effects were not corrected: a Yeh--Hummer estimate gives
$\Delta D = 2.837\,k_\text{B} T/(6\pi\eta L) \approx 8 \times 10^{-6}$\,nm$^2$/ps at
100\,K rising to $\approx 9\times 10^{-4}$\,nm$^2$/ps at 300\,K \cite{yeh2004system}. Since the AA
and UA models share roughly the same box size, this bias is common to all
three and cancels in the reconstruction errors that are the focus of this work;
it affects only the absolute comparison of $D_\mathrm{s}$ with experiment.
For each temperature, five independent simulations with
different random seeds were performed. Reported results correspond to the
average over these five replicas, and statistical uncertainties were
estimated from the corresponding standard deviations. All simulation scripts
are available in a DaRUS repository~\cite{darus-4494_2024}.

\subsection*{UA molecular dynamics}

\noindent United-atom (UA) molecular dynamics simulations of liquid propane
were performed following the same protocol as the AA simulations, including
the same temperature range, pressure, timestep, and simulation duration. In the UA model, each propane molecule is
represented by three beads (Fig.\,\ref{Fig:figure}\,b), with molecular topologies obtained from the ATB
\cite{malde11a} and interactions described by the GROMOS 54A7 force field
\cite{schmid11a}. All simulation scripts are available in the same DaRUS
repository~\cite{darus-4494_2024}.

\subsection*{Reverse coarse-graining procedure}

\noindent In this section, we outline the reverse coarse-graining procedure
employed to reconstruct atomistic details from UA trajectories. Positions of both carbon and hydrogen atoms are determined by assuming that
atoms are placed according to the equilibrium molecular geometry
defined by the force-field bond lengths and angles.

At equilibrium, an isolated propane molecule is symmetric with respect to
the plane $\mathrm{P}_1$ (dashed lines in Fig.~\ref{Fig:figure}\,c) containing the middle carbon $\mathrm{C}_2$
(located at position ${\bf R}_\mathrm{C2}$) and its corresponding hydrogen
atoms, $\mathrm{H}_4$ and $\mathrm{H}_5$ (positions ${\bf R}_\mathrm{H4}$
and ${\bf R}_\mathrm{H5}$).
It is also symmetric with respect to the plane $\mathrm{P}_2$ containing
all three carbon atoms, $\mathrm{C}_1$, $\mathrm{C}_2$, and $\mathrm{C}_3$.
In the GROMOS 54A7 force field~\cite{schmid11a}, the equilibrium distance
between a hydrogen atom and its corresponding carbon atom is
$s = 1.094$\,\AA{}, and the equilibrium distance between two neighboring carbon atoms
is $1.53$\,\AA{}. The geometry of the molecule is further determined by
four angles: the equilibrium angle between the middle carbon and its two
hydrogen atoms is $\alpha = 106.75^\circ$; the angle between a side carbon,
the middle carbon, and its hydrogen atom is $\beta = 109.5^\circ$; the
angle between the middle carbon, a side carbon, and one of its
hydrogen atoms is
$\delta = 111^\circ$; and the angle between a side carbon and two of its
hydrogen atoms is $\gamma = 107.57^\circ$ (Fig.~\ref{Fig:figure}\,c).

The first step in the reverse coarse-graining procedure is to obtain the carbon
positions, ${\bf R}_\mathrm{C1}$, ${\bf R}_\mathrm{C2}$, and
${\bf R}_\mathrm{C3}$, from the center-of-mass (COM) positions,
${\bf R}_\mathrm{COM1}$, ${\bf R}_\mathrm{COM2}$, and
${\bf R}_\mathrm{COM3}$. Denoting the hydrogen and
carbon masses by $m_\mathrm{H}$ and $m_\mathrm{C}$, respectively, the
middle carbon position ${\bf R}_\mathrm{C2}$ is obtained as
\begin{equation}
    {\bf R}_\mathrm{C2} = {\bf R}_\mathrm{COM2} - R_\mathrm{shift,m}
    \frac{{\bf R}_\mathrm{COM2} - {\bf R}_\mathrm{aux}}
    {|{\bf R}_\mathrm{COM2} - {\bf R}_\mathrm{aux}|},
\end{equation}
with the auxiliary vector ${\bf R}_\mathrm{aux}$ pointing to the midpoint between COM positions
1 and 3,
\begin{equation}
    {\bf R}_\mathrm{aux} = \frac{{\bf R}_\mathrm{COM1} +
    {\bf R}_\mathrm{COM3}}{2},
\end{equation}
and
\begin{equation}
    R_\mathrm{shift,m} = \frac{2 m_\mathrm{H}\,s\,\cos(\alpha/2)}
    {m_\mathrm{C} + 2 m_\mathrm{H}},
    \label{eq:shift_m}
\end{equation}
where $R_\mathrm{shift,m}$ is the displacement of the COM from the middle
carbon atom due to its two hydrogen atoms. Eq.~(\ref{eq:shift_m}) is
derived by comparing the positions of the carbon atom, the COM, and the
partial COM of the two hydrogen atoms alone.
For the side carbon ${\bf R}_\mathrm{C1}$, we find
\begin{equation}
    {\bf R}_\mathrm{C1} = {\bf R}_\mathrm{COM1} - R_\mathrm{shift,s}
    \frac{{\bf R}_\mathrm{COM1} - {\bf R}_\mathrm{C2}}
    {|{\bf R}_\mathrm{COM1} - {\bf R}_\mathrm{C2}|},
    \label{Eq:RC1}
\end{equation}
where
\begin{equation}
    R_\mathrm{shift,s} = \frac{3 m_\mathrm{H}\,s\,\cos(\pi - \delta)}
    {m_\mathrm{C} + 3 m_\mathrm{H}}.
\end{equation}
Here, $R_\mathrm{shift,s}$ is the displacement of the COM from the side
carbon atom due to its three hydrogen atoms. Similarly to
Eq.~(\ref{eq:shift_m}), $R_\mathrm{shift,s}$ is derived by comparing the
positions of the carbon atom, the COM, and the partial COM of the three
hydrogen atoms alone. An analogous expression to Eq.~(\ref{Eq:RC1}) holds
for ${\bf R}_\mathrm{C3}$, when replacing ${\bf R}_\mathrm{C1} \rightarrow
{\bf R}_\mathrm{C3}$ and ${\bf R}_\mathrm{COM1} \rightarrow
{\bf R}_\mathrm{COM3}$.
Periodic boundary conditions are accounted for by unfolding the COM
positions before reconstructing the carbon coordinates and refolding
the resulting positions into the simulation box afterward. 
As can be seen from the equations, the positions
of the carbon atoms are determined based on the angles and symmetries of
the equilibrium configuration of the propane molecule. These equations
do not account for fluctuations in the bond lengths and angles.

In a second step, the hydrogen positions are reconstructed from the
carbon positions.
We define the difference vectors between the carbon positions
${\bf R}_1 = {\bf R}_\mathrm{C2} - {\bf R}_\mathrm{C1}$,
${\bf R}_2 = {\bf R}_\mathrm{C2} - {\bf R}_\mathrm{C3}$, and
${\bf R}_3 = {\bf R}_1 - {\bf R}_2$.
From the equilibrium configuration of the molecule, the moduli of the
vectors pointing from a carbon atom to its hydrogen atoms satisfy
\begin{equation}
    |{\bf s}_i| = s = 1.094\text{ \AA},
    \label{Eq:modulus}
\end{equation}
which holds for all eight hydrogen atoms ($i = 1,\ldots,8$). For the side
carbons,
\begin{equation}
    {\bf s}_i \cdot {\bf R}_{j} =
    s\,R_{j}\,\cos\delta
    \label{Eq:sidecarb}
\end{equation}
with $\delta = 111^\circ$, for $i = 1,2,3$ if $j = 1$ and $i = 6,7,8$
if $j = 3$ (Fig.~\ref{Fig:figure}\,c). Assuming that the upper
hydrogen atoms lie in the plane defined by ${\bf R}_1$ and ${\bf R}_2$,
\begin{equation}
    {\bf s}_i \cdot \left({\bf R}_1 \times {\bf R}_2\right) = 0,
    \label{Eq:plane}
\end{equation}
with $i = 1, 6$. Combining Eqs.~(\ref{Eq:modulus}), (\ref{Eq:sidecarb}),
and (\ref{Eq:plane}), we obtain the positions of ${\bf s}_1$ and
${\bf s}_6$. Here, it is important to note that we obtain two possible
solutions for each hydrogen position. The physically correct solution is
determined by selecting the solution that is farther from the opposite
side carbon. Using additionally
\begin{equation}
    {\bf s}_i \cdot {\bf s}_j = s^2\,\cos\gamma
\end{equation}
with $i = 1$ and $j = 2,3$, or $i = 6$ and $j = 7,8$, together with
Eqs.~(\ref{Eq:modulus}) and (\ref{Eq:sidecarb}), we obtain the positions
of ${\bf s}_2$, ${\bf s}_3$, ${\bf s}_7$, and ${\bf s}_8$.

Finally, we compute the hydrogen positions for the middle carbon, assuming
that the angle $\alpha$ between the two hydrogen atoms is fixed. Accordingly, ${\bf s}_4$
and ${\bf s}_5$ form an angle $\alpha/2$ with the symmetry axis defined by the
intersection of planes $P_1$ and $P_2$ (Fig.~\ref{Fig:figure}\,c). A vector parallel to this axis,
${\bf R}_\mathrm{ref}$, is given by
\begin{equation}
    {\bf R}_\mathrm{ref} = {\bf R}_1 - {\bf R}_\mathrm{aux2},
\end{equation}
with
\begin{equation}
    {\bf R}_\mathrm{aux2} = R_1\,\cos(\xi)\,\frac{{\bf R}_3}{R_3},
\end{equation}
where $\cos(\xi)$ is obtained from
\begin{equation}
    {\bf R}_1 \cdot {\bf R}_3 = R_1\,R_3\,\cos(\xi).
\end{equation}
The two middle hydrogen atoms satisfy
\begin{equation}
    {\bf s}_\mathrm{sag} \cdot {\bf R}_\mathrm{ref} = 0,
    \label{Eq:Rref}
\end{equation}
and lie in the plane perpendicular to ${\bf R}_3$,
\begin{equation}
    {\bf s}_\mathrm{sag} \cdot {\bf R}_3 = 0,
    \label{Eq:R3}
\end{equation}
for $i = 4, 5$ with ${\bf s}_\mathrm{sag} = {\bf s}_5-{\bf s}_4$. Combining Eqs.~(\ref{Eq:modulus}), (\ref{Eq:Rref}), and
(\ref{Eq:R3}) yields the positions of ${\bf s}_4$ and ${\bf s}_5$.

Once again, in determining the positions of the hydrogen atoms, fluctuations
in the C-H bond length $s$ and the H-C-H angles $\alpha$, $\gamma$, and $\delta$ are neglected.
Only fluctuations in the C-C bond length and the $\beta$-angle are accounted for
in the UA model.

\subsection*{Systems and trajectories analyzed}

Two simulated systems were considered, AA and UA, each simulated across the
whole temperature range with five independent replicas (see above).
Based on these simulations, three different sets of trajectories were
analyzed using $^1$H-NMR:

\begin{itemize}
\item AA: original trajectories obtained directly from the AA simulations
performed using GROMACS.
\item AAr: reconstructed AA trajectories, generated by applying the reverse
coarse-graining procedure to the center-of-mass trajectories calculated from
the AA simulations. The AAr trajectories are expected to closely resemble the
AA trajectories, since the molecules undergo identical translational and
rotational motions in both cases. AA and AAr thus correspond to the same simulated
system, and differ only in the exact positions of the atoms, as a
result of our reconstruction protocol.
\item UAr: reconstructed UA trajectories, generated by applying the reverse
coarse-graining procedure to the UA simulations. The UAr trajectories are
expected to differ significantly from the AA trajectories for two reasons:
(1) the structure and dynamics of the UA and AA systems are intrinsically different
\cite{padding02a, fritz11a, fu13b, dasilva20a}, and
(2) additional differences are introduced by the reconstruction procedure, as
already discussed for the AAr trajectories.
\end{itemize}

\subsection*{$^1$H-NMR relaxation rates}

\noindent The $^1$H-NMR relaxation rate $R_1$ is calculated from
the autocorrelation function of fluctuating magnetic dipole--dipole
interactions~\cite{mcconnell87a, korb94a, kimmich04a, singer17a}:
\begin{equation}
G (\tau) = \left< F_2^{(0)} (\mathbf{r}_{ij} (\tau)) F_2^{*(0)} (\mathbf{r}_{ij} (0)) \right>_{ij,\tau},
\label{eq:G}
\end{equation}
where
\begin{equation}
F_2^{(0)} (\mathbf{r}_{ij} (\tau)) =
\frac{3 \cos^2 \theta_{ij}(\tau) - 1}{r_{ij}^3 (\tau)}
\label{eq:Fij}
\end{equation}
is the $m=0$ order component of the rank-2 dipolar spherical harmonic 
associated with the internuclear vector $\mathbf{r}_{ij}$ between spins $i$ and $j$.
$\mathbf{r}_{ij}$ has magnitude $r_{ij}$ and
orientation $\Omega_{ij} = (\theta_{ij}, \varphi_{ij})$ relative to the
applied static magnetic field pointing along the $\mathbf{e}_z$ axis.
In Eq.~\eqref{eq:G}, $\langle \cdot \rangle_{ij,\tau}$ denotes an average over all spin
pairs and time origins.

The relaxation rate $R_{1}$ is given by
\begin{equation}
R_{1} = \frac{K}{6} \left[J (\omega_0) + 4 J (2 \omega_0) \right],
\label{eq:T1RT}
\end{equation}
where $J(\omega)$ is the spectral density obtained as the Fourier transform
of $G(\tau)$.
This expression assumes isotropic orientational and translational averaging.
$\omega_0 = \gamma B_0$ is the Larmor frequency, and $\gamma$
is the gyromagnetic ratio for $^1$H with spin $I = 1/2$. The constant $K$ is
\begin{equation}
K = \frac{3}{2}\left(\frac{\mu_0}{4 \pi}\right)^2 \hslash^2 \gamma^4 I (I+1),
\label{eq:K}
\end{equation}
with $\mu_0$ the vacuum permeability. All calculations were performed using
NMRDfromMD \cite{nmrdfrommd}.

In simulations, the intra- (R) and intermolecular (T) contributions to
$R_1$ can be separated by partitioning, for each spin $i$, the sum over
$j$ into two subsets: $j \in M_i$, comprising spins belonging to the
same molecule as $i$ (with $j \neq i$), and $j \notin M_i$, comprising
spins belonging to different molecules. With this partitioning, the
autocorrelation function decomposes as $G(\tau) = G_\mathrm{R}(\tau) +
G_\mathrm{T}(\tau)$. In isotropic fluids, R is typically associated with
rotational motion and T with translational motion. Because the Fourier transform is a linear operation, the corresponding
spectral densities $J_\mathrm{R}$ and $J_\mathrm{T}$ yield additive
contributions to the relaxation rate, $R_1 = R_{1 \text{R}} + R_{1 \text{T}}$.

\subsection*{Analyzing structural and dynamical contributions}

\noindent Since the NMR relaxation rates depend on both the structure and dynamics 
of the system, it is insightful to analyze these contributions separately. 
This can be achieved by calculating either the correlation functions 
in the limit $\tau \to 0$, $G_\text{R,T} (0)$, which provides information on the 
structural properties of the system, or the characteristic decorrelation times, $\tau_\text{R,T}$,
which offer insight into the dynamics.

The decorrelation times can be defined as the normalized integral of
the autocorrelation functions:
\begin{equation}
\tau_\text{R,T} = \dfrac{1}{G_\text{R,T} (0)} \int_0^\infty G_\text{R,T} (t) \, \mathrm{d} t.
\label{eq:tau}
\end{equation}
$\tau_\text{R,T}$ is the area under the normalized correlation
function, giving a single characteristic decay timescale for
$G_\text{R,T}$.

From the value of $G_\text{R,T} (0)$, one can 
calculate the so-called second moment $\Delta \omega_\text{R,T}^2$ of the
dipole-dipole interaction~\cite{cowan97a}:
\begin{equation}
\Delta \omega_\text{R,T}^2 = \frac{K}{2} G_\text{R,T} (0).
\label{eq:Dw}
\end{equation}
We refer to the square root of the second moment, $\Delta \omega_\text{R,T}$, as the linewidth.
For bulk fluid systems, it is a reasonable approximation to assume that the fluctuations in inter-spin distance $r_{ij} (t)$ and 
orientation $\theta_{ij} (t)$ are uncorrelated~\cite{singer17a}.
Then, we have
\begin{equation}
\Delta \omega_\text{R,T}^2 \propto \left< \dfrac{1}{r_{ij}^6 (0)} \right>_{ij, \tau},
\label{second-moment}
\end{equation}
revealing that the second moment strongly depends on the inter-spin distance $r_{ij}$, and
is particularly sensitive to short range interactions.

In the fast motion regime, where $\omega_0 \tau_\text{R,T} \ll 1$, one can write~\cite{singer17a}:
\begin{equation}
R_{1, \text{R,T}} \approx \dfrac{10}{3} \Delta \omega_\text{R,T}^2 \tau_\text{R,T}.
\label{eq:R1Dwtau}
\end{equation}
For the molecular systems considered here, $\tau_\text{R,T}$ is at
most about $100$\,ps (see the Results section below), and therefore
$\omega_0 \tau_\text{R,T} < 0.1$ for the lowest frequencies considered here,
corresponding to $\omega_0 = 2 \pi \times 40 ~ \text{MHz}$. Eq.\,\eqref{eq:R1Dwtau}
is therefore expected to hold, as will be shown later.
More information about the method and theory
can be found in Refs.\,\cite{bloembergen48a,torrey53a,abragam61a,
cowan97a,grivet05a,singer17a}.

\section{Results}

\subsection{Basic quantities}

\begin{figure}
\centering
\includegraphics[width=\linewidth]{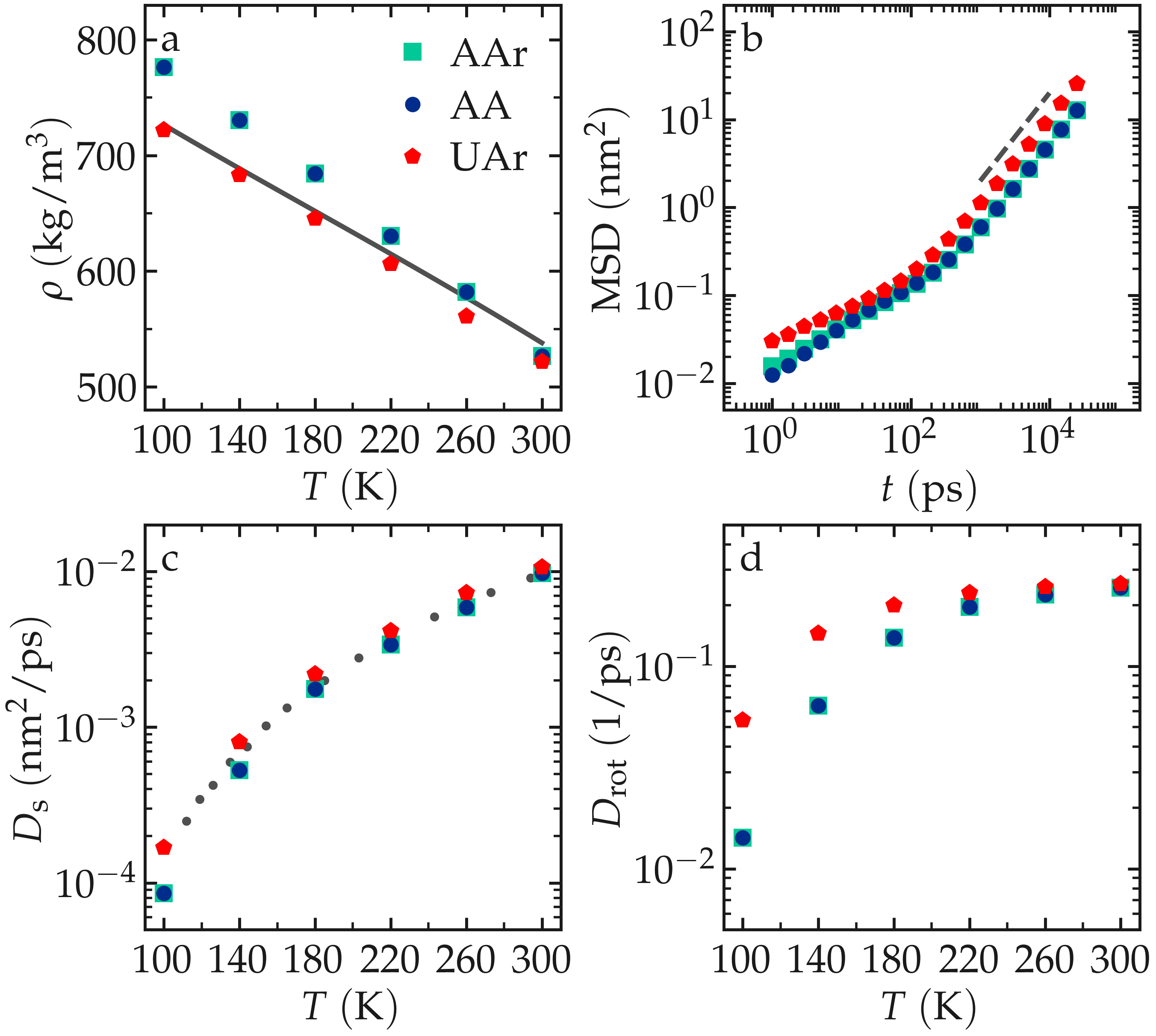}
\caption{
(a) System density $\rho$ as a function of temperature $T$ for AA
(blue disks), AAr (cyan squares), and UAr (red pentagons)
simulations of liquid propane. The line is the reference equation
of state from Ref.~\cite{lemmon2009thermodynamic} at pressure $p = 250$\,bar evaluated with
CoolProp~\cite{bell2014pure}.
(b) Mean square displacement (MSD) as a function of time $t$ at
$T = 100$\,K, computed from hydrogen atom positions. The dashed line
indicates a slope of 1.
(c) Self diffusion coefficient, $D_\text{s}$, calculated from MSD as a function of $T$.
Gray dots are NMR pulsed-field-gradient measurements of liquid
propane at $p = 250$\,bar from Ref.~\cite{greiner1991self}.
(d) Rotational diffusion coefficient, $D_\mathrm{rot}$, calculated from the second-order
orientational correlation function $C_2(t)=\langle P_2[\mathbf{u}(t)\cdot\mathbf{u}(0)]\rangle$,
where $\mathbf{u}$ is the unit vector along the molecular axis defined by terminal carbon atoms.
}
\label{Fig:generic}
\end{figure}

\noindent We first extract basic quantities from the three trajectories to
identify their differences and similarities. The system density $\rho$
was calculated across all temperatures $T$ (Fig.\,\ref{Fig:generic}\,a).
As expected, $\rho$ decreases from approximately 750 to 500\,kg/m$^3$
as the temperature increases. By construction, the AAr and AA
trajectories yield identical densities. A significant difference is
observed between the AA and UAr models: at the lowest temperature,
the UAr model exhibits a lower density than AA, suggesting
stronger repulsive interactions in the UA force field. At higher
temperatures the two models converge, with densities becoming nearly
identical at $T = 300$\,K. Comparison with the reference equation
of state of Ref.~\cite{lemmon2009thermodynamic} at $p = 250$\,bar
(line in Fig.\,\ref{Fig:generic}\,a) shows that the UAr model
reproduces the density accurately over the considered temperature range,
whereas the AA model overestimates it at low $T$. These differences between AA and
UAr models are relevant for the subsequent analysis, as density variations directly affect typical
intermolecular distances, and therefore internuclear distances $r_{ij}$, with consequences
for the NMR relaxation rates [see Eqs.\,(\ref{eq:G})--(\ref{eq:R1Dwtau})].

We note that the GROMOS force field used here was parametrized
using condensed-phase properties near room temperature \cite{schmid11a, reif12a};
therefore, its transferability to significantly lower temperatures is expected to
be limited. The deviations of the AA model from the reference density
\cite{lemmon2009thermodynamic} observed below 300\,K are
therefore not entirely unexpected. A detailed analysis of the origin of these
discrepancies is beyond the scope of the present work, particularly since the MD
simulations are used primarily to benchmark the reconstruction strategy and the
subsequent NMR measurements, rather than to identify the most accurate force
field for propane.

As an initial assessment of the system dynamics, we calculated the
mean square displacement (MSD) for the AA, AAr, and UAr trajectories
from the positions of the hydrogen atoms. At the lowest temperature,
$T = 100$\,K, the results reveal a marked difference between the AA
and UA models (Fig.\,\ref{Fig:generic}\,b). For times shorter
than 100\,ps, we observe subdiffusive behavior, likely due to a caging effect in the fluid.
In this regime, the UAr trajectory exhibits
a larger MSD than AA, consistent with the lower density of the UA
model at this temperature (Fig.\,\ref{Fig:generic}\,a), which implies
a larger mean free path. At longer times, the UA MSD
is slightly higher than the AA MSD, suggesting faster diffusion in
the UA model, a trend also observed at temperatures larger than $100$~K
(Fig.\,\ref{Fig:MSD}). At higher temperatures, the absolute difference
in MSD between AA and UA vanishes, and the two models yield nearly
identical self diffusion coefficients, $D_\text{s}$ (Fig.\,\ref{Fig:generic}\,c).
These values are in good agreement with the NMR
measurements of Greiner-Schmid et al.~\cite{greiner1991self}
at $p = 250$\,bar, which cover the range $T \geq 112$\,K.

The rotational diffusion coefficient, $D_\mathrm{rot}$, was obtained from
the second-order orientational correlation
function $C_2(t)=\langle P_2[\mathbf{u}(t)\cdot\mathbf{u}(0)]\rangle$, where $P_2(x)=\frac{1}{2}(3x^2-1)$ is the second-order Legendre polynomial
and $\mathbf{u}$ is the unit vector connecting the two terminal carbon atoms.
$D_\mathrm{rot}$ shows a similar trend as $D_\text{s}$: the UAr model exhibits substantially faster
rotational dynamics at low temperature, with $D_\mathrm{rot}$ up to about four times
larger than for AA. 
Both models converge toward similar rotational
diffusion coefficients at higher temperatures (Fig.\,\ref{Fig:generic},d).

We now compare the original AA trajectory with the reconstructed AAr trajectory.
The MSDs from the AA and AAr trajectories overlap for $t > 10$\,ps,
but show slight deviations at shorter times, with the reconstructed
trajectory yielding a marginally higher MSD (Fig.\,\ref{Fig:generic}\,b). This is expected, since
atom positions in the reconstructed trajectory are recalculated
independently for each frame, without memory of prior positions or
intramolecular interactions, effectively suppressing some high-frequency
motions. One such suppressed motion is methyl (CH$_3$) rotation
about the C--C bonds, which is frozen by construction in the
reconstructed trajectories but remains active in AA.
This should be kept in mind in the following, since NMR relaxation
calculations rely on correlation functions that are also sensitive to
high-frequency motion.

\subsection{Radial distribution functions}

\begin{figure}
\centering
\includegraphics[width=\linewidth]{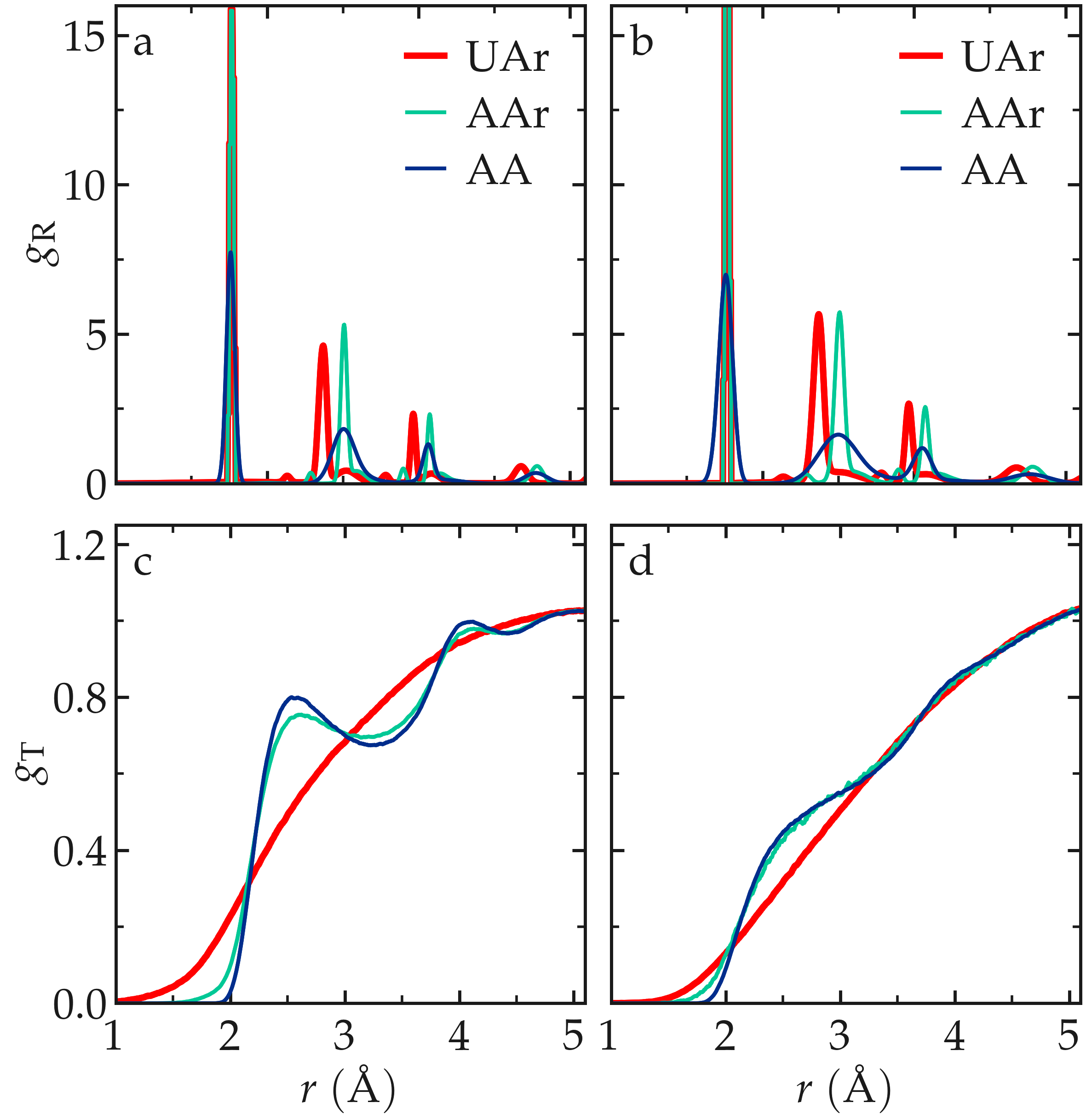}
\caption{
a)~Intramolecular radial distribution function (RDF) between hydrogen atoms,
$g_\text{R}$, as a function of interatomic distance $r$, calculated from AA
(blue line), AAr (cyan line), and UAr (red pentagons) trajectories at
$T = 100$\,K.
b)~Intramolecular RDF, $g_\text{R}$, at $T = 300$\,K.
c)~Intermolecular RDF, $g_\text{T}$, at $T = 100$\,K.
d)~Intermolecular RDF, $g_\text{T}$, at $T = 300$\,K.}
\label{Fig:RDF}
\end{figure}

\noindent Radial distribution function (RDF) analysis between hydrogen atoms was used to
identify differences between AA, AAr, and UAr. Intramolecular RDF measurements,
$g_\text{R}(r)$, show that the reconstructed trajectories (AAr and UAr) display
sharper peaks compared to the original AA trajectories
(Fig.\,\ref{Fig:RDF}\,a\,b, Figs.\,\ref{Fig:RDFb}-\ref{Fig:RDFc}). This sharpening is expected, as the reverse
coarse-graining procedure places hydrogen atoms at equilibrium positions in each
frame, suppressing thermal fluctuations. A notable difference also exists between
the AAr and UAr trajectories: secondary peaks are shifted toward smaller $r$ in
UAr compared to AAr, suggesting that the UAr model yields slightly more compact
molecules.

The intermolecular RDF, $g_\text{T}(r)$, calculated between hydrogen atoms from
different molecules, reveals significant discrepancies between the AA/AAr and UAr
trajectories. For both AA and AAr trajectories, $g_\text{T}(r)$ exhibits a
pronounced peak near $r = 2.5$\,\AA{}, which is absent in the UAr data. Instead,
UAr trajectories show a gradual increase in $g_\text{T}(r)$ over the range
$r \in [1, 5]$\,\AA{} (Fig.\,\ref{Fig:RDF}\,c\,d, Fig.\,\ref{Fig:RDFb}), suggesting weaker local
fluid structuring in the UA model compared to AA. Notably, $g_\text{T}(r)$
from AAr exceeds that from AA at short distances ($r < 2$\,\AA{}), while
displaying smaller peak values (near $r \approx 2.5$\,\AA{} and $r \approx 4$\,\AA{}).
These differences between the AA and AAr intermolecular RDF are likely a consequence of the lack of intermolecular
interactions during trajectory reconstruction (each molecule is reconstructed
independently from its surroundings), leading to unrealistically
short distances between hydrogen atoms belonging to different molecules. Such changes
in average interatomic distances are expected to impact NMR calculations,
which are highly sensitive to the shortest interatomic distances.

\subsection{$^1$H-NMR relaxation}

\begin{figure}
\centering
\includegraphics[width=\linewidth]{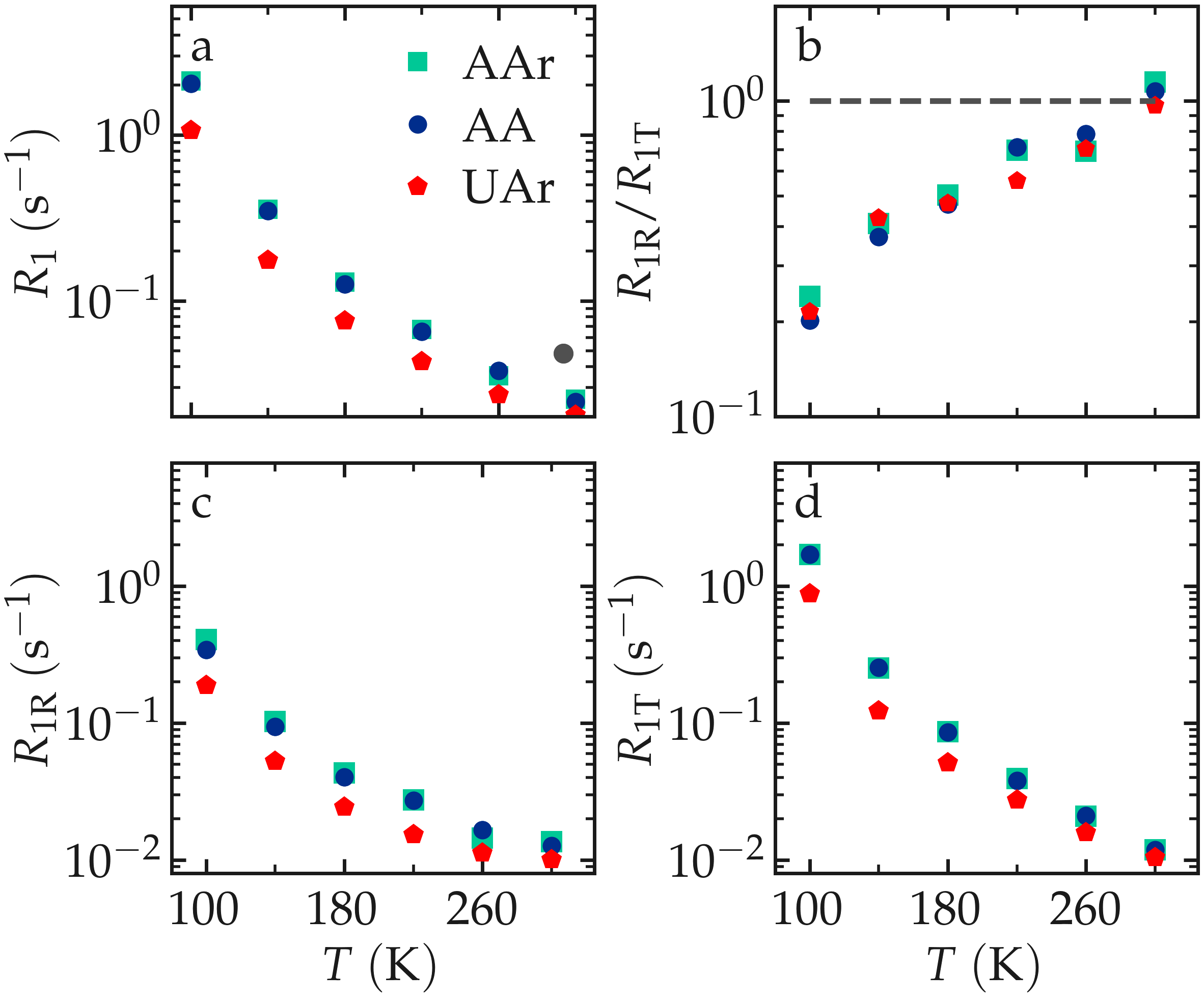}
\caption{
a)~$^1$H-NMR relaxation rate $R_1$ as a function of the system temperature, $T$,
for AA (blue disks), AAr (cyan squares), and UAr (red pentagons) simulations
of liquid propane. Here, $R_1$ is measured at the lowest frequency available, $f_0$.
The gray disk is interpolated from experimental data from Ref.~\cite{zhang2002nmr}.
b)~Ratio between intra, $R_{1 \text{R}}$, and intermolecular, $R_{1 \text{T}}$,
contributions to $R_1$ as a function of $T$ for AA, AAr, and UAr trajectories.
c)~Intramolecular relaxation rate, $R_{1 \text{R}}$, as a function of the
temperature $T$.
d)~Intermolecular relaxation rate, $R_{1 \text{T}}$.
}
\label{Fig:R1vsT}
\end{figure}

\noindent The $^1$H-NMR relaxation rate $R_1$ was extracted from the AA
simulations across the temperature range. $R_1$ was
calculated at the lowest available frequency, $f_0$, which is set by the simulation
duration and depends on the temperature (Table~\ref{tab:durations}). Our
results indicate a substantial decrease in $R_1$ by two orders of
magnitude as the temperature $T$ increases from 100\,K to 300\,K (Fig.\,\ref{Fig:R1vsT}\,a).
This decrease in $R_1$ with increasing $T$ is
consistent with expected behavior in liquids and is understood to arise from
faster molecular motion at higher temperatures, leading to less efficient spin
relaxation~\cite{krynicki66a, calero15a, singer18a}. Additionally, part of the
decrease in $R_1$ may be attributed to a reduction in density as $T$ increases
(Fig.\,\ref{Fig:generic}\,a), which increases the average intermolecular
distances and may therefore weaken relaxation. The relative effect of the
density reduction on $R_1$ will be discussed later, when analyzing the linewidth
$\Delta \omega$. For comparison, interpolating the experimental $R_1$ data of
liquid propane reported in Ref.~\cite{zhang2002nmr} to $p = 250$\,bar yields
$R_1 = 0.05$\,s$^{-1}$ at $T = 293$\,K (gray disk in Fig.\,\ref{Fig:R1vsT}\,a).
The closest measured pressure in Ref.~\cite{zhang2002nmr} is $p = 279$\,bar,
for which $R_1 = 0.053$\,s$^{-1}$. Both values are about a factor of two above
the $R_1$ obtained from the MD simulations at $T = 300$\,K. This
difference is partly expected because of the frequency mismatch: the experiments were
performed at a $^1$H Larmor frequency of 89\,MHz, close to the low-frequency
limit, whereas the simulated $R_1$ at $300$\,K is evaluated at
$f_0 = 4762$\,MHz (Table~\ref{tab:durations}), where the intermolecular spectral
density has not fully reached a plateau (Fig.\,\ref{Fig:spectrum_all}).

By examining the $R_{1 \mathrm{R}} / R_{1 \mathrm{T}}$ ratio,
we observe a crossover from an intermolecular interaction-dominated regime
($R_{1 \mathrm{R}} / R_{1 \mathrm{T}} < 1$ for $T \lesssim 300\,\mathrm{K}$)
to an intramolecular interaction-dominated regime ($R_{1 \mathrm{R}} /
R_{1 \mathrm{T}} > 1$ at $T \gtrsim 300\,\mathrm{K}$),
with the crossover located near $T \approx 300\,$K, at the upper edge of the
temperature range studied here (Fig.\,\ref{Fig:R1vsT}\,b). Qualitatively similar
transitions from intermolecular to intramolecular-dominated regimes have been
observed for molecules of varying sizes, where large molecules are dominated by
intramolecular interactions~\cite{singer17a}, as well as for glycerol across a
wide temperature range~\cite{valiya24a}. The physical origin of this transition
is discussed in more detail in the Discussion section below.

The NMR relaxation rates $R_1$ were also calculated from the reconstructed UAr
trajectories across the whole temperature range. Our results demonstrate a
systematic difference between the AA and UAr relaxation rates
(Fig.\,\ref{Fig:R1vsT}\,a), with the largest deviation observed at the lowest
temperature, where $R_1$ is reduced by approximately a factor of two compared
to the AA simulations. These differences between AA and UAr relaxation rates at
low temperature are consistent with the structural and dynamical differences
between the two models (Fig.\,\ref{Fig:generic}-\ref{Fig:RDF}). In particular,
the UAr model is less dense and exhibits faster dynamics than the AA model,
both of which are expected to lead to weaker relaxation and thus lower $R_1$
values.

To identify the source of the discrepancies between AA and UAr trajectories,
we separated the NMR relaxation rates into their intramolecular ($R_{1 \mathrm{R}}$)
and intermolecular ($R_{1 \mathrm{T}}$) components (Fig.\,\ref{Fig:R1vsT}\,c-d).
Our results show that both $R_{1 \mathrm{R}}$ and $R_{1 \mathrm{T}}$ from UAr are
shifted toward lower values compared with AA, with the difference between UAr and AA
being the largest at low temperature (Fig.\,\ref{Fig:R1vsT}\,c\,d).

Finally, to isolate the effect of reverse coarse-graining on the
calculation of $^1$H-NMR relaxation rates, we calculated $R_1$ from the
reconstructed trajectories, AAr. Our results show excellent agreement between
the original AA and reconstructed AAr trajectories across all temperatures,
with the only noticeable difference being a slight overestimate of
$R_1$ at the lowest temperature (Fig.\,\ref{Fig:R1vsT}\,a), with a maximum
deviation of about 5\%. This agreement is also evident in the intra- and
intermolecular contributions, which closely align over the full temperature
range (Fig.\,\ref{Fig:R1vsT}\,b--d), except for a deviation of up to 15\% in
$R_{1\mathrm{R}}$ at the lowest temperature. These observations suggest that
the reverse coarse-graining process introduces a small yet measurable error
in the calculated relaxation rates of propane.

Fig.\,\ref{Fig:R1vsT} reports $R_1$ only at the lowest available frequency,
and it is therefore useful to also examine the effect of reconstruction across
the full frequency spectrum (Fig.\,\ref{Fig:spectrum_all}, Fig.\,\ref{Fig:spectrum}, Fig.\,\ref{Fig:correlation_all}).
This analysis reveals no significant frequency-dependent artifacts, as evidenced by the
overall agreement between AA and AAr across all frequencies. A consistent
picture is obtained from the time-correlation functions, which likewise show no
pronounced deviations at specific times between AA and AAr trajectories
(Fig.\,\ref{Fig:correlation}).

Finally, we validated the decomposition of $R_1$ into structural and dynamical
contributions [Eq.\,\eqref{eq:R1Dwtau}] by comparing relaxation rates obtained
directly from the spectral densities with those predicted from $10/3 (\Delta \omega)^2 \tau$.
The agreement between the two is excellent over
all temperatures (Fig.\,\ref{Fig:comparison}), confirming
that the decomposition provides a reliable basis for interpreting the
structural and dynamical origins of the reconstruction error discussed below.

\subsection{Structural analysis}

\noindent NMR relaxation rates are governed by both structural and dynamical
properties of a system [see Eqs.\,(\ref{eq:tau}-\ref{eq:R1Dwtau})]. To
assess how the reverse coarse-graining protocol affects $R_1$, we first
consider its structural contributions separately.
Dynamical effects
are discussed in the following subsection.

\begin{figure}
\centering
\includegraphics[width=\linewidth]{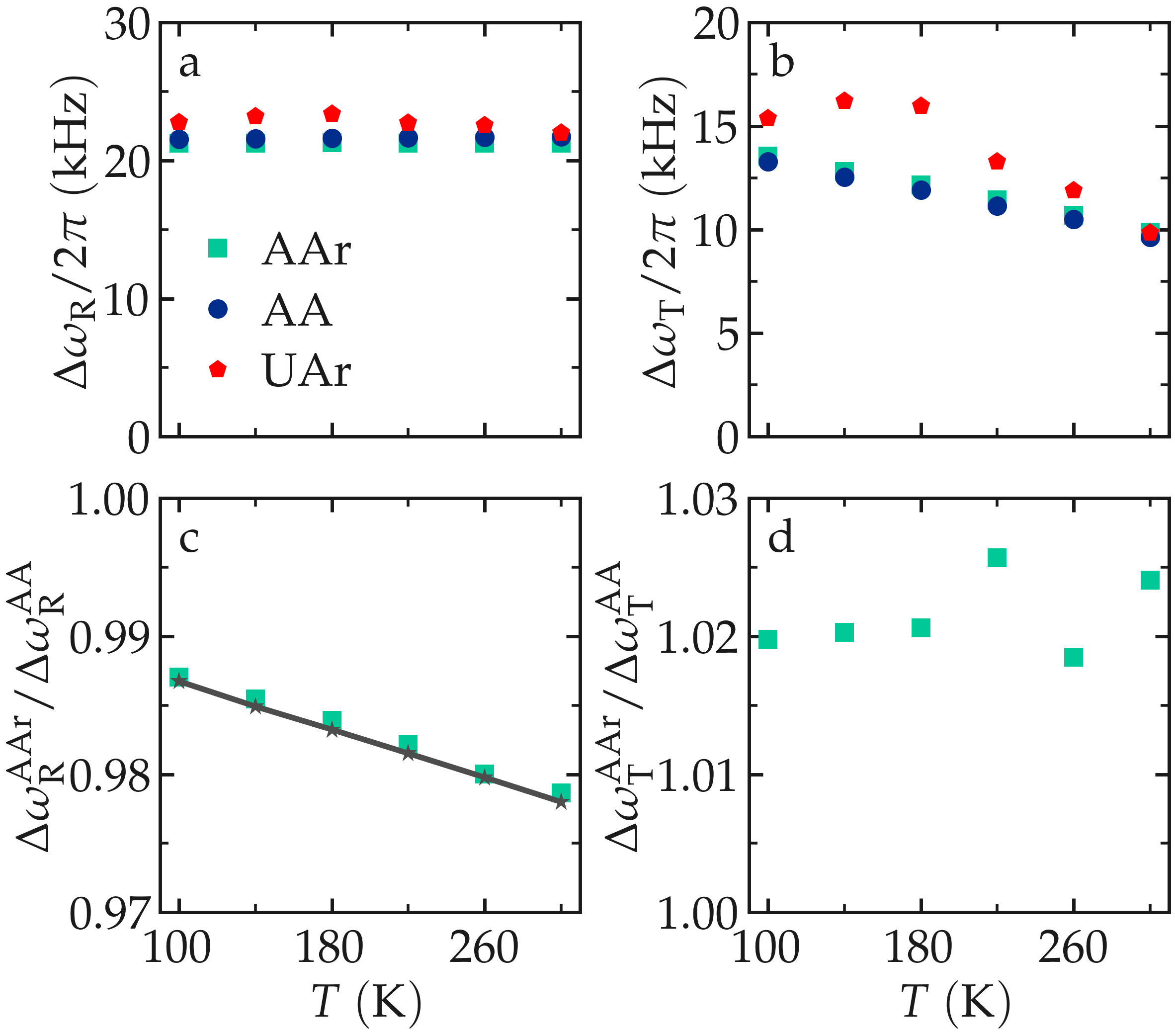}
\caption{
a)~Intramolecular linewidth $\Delta\omega_\mathrm{R}$ as a function of
temperature $T$, calculated from AA (blue disks), AAr (cyan squares), and
UAr (red pentagons) trajectories.
b)~Intermolecular linewidth $\Delta\omega_\mathrm{T}$ as a function of
temperature $T$.
c)~Ratio of the intramolecular linewidths,
$\Delta\omega_\mathrm{R}^{\mathrm{AAr}} /
\Delta\omega_\mathrm{R}^{\mathrm{AA}}$ (symbols). The solid line with star markers
is the Eq.~\eqref{eq:domega_ratio} based on the measured bond-length
fluctuations extracted from the intramolecular RDF.
d)~Ratio of the intermolecular linewidths,
$\Delta\omega_\mathrm{T}^{\mathrm{AAr}} /
\Delta\omega_\mathrm{T}^{\mathrm{AA}}$, as a function of temperature.
}
\label{Fig:Domega}
\end{figure}

The intramolecular linewidth, $\Delta \omega_\mathrm{R}$, measured for AA trajectories, 
remains nearly constant across the temperature range,
showing only a modest increase with temperature from $2\pi \times 21.5$\,kHz to $2\pi \times 21.7$\,kHz
(blue disks in Fig.\,\ref{Fig:Domega}\,a). In contrast, the
intermolecular linewidth, $\Delta \omega_\mathrm{T}$, decreases from about
$2\pi \times 13$\,kHz to $2\pi \times 10$\,kHz (blue disks in Fig.\,\ref{Fig:Domega}\,b).
This decrease is consistent with the reduction in density with increasing temperature:
a less dense fluid exhibits larger typical intermolecular separations, which in turn leads to smaller
values of $\Delta \omega_\mathrm{T}$.

As a zeroth-order approximation, since
$\Delta \omega_\mathrm{T}^2 \propto \langle r_{ij}^{-6} \rangle$
[Eq.\,\eqref{second-moment}], and assuming
$r_{ij} \propto \rho^{-1/3}$, one would expect
$\Delta \omega_\mathrm{T} \propto \rho$, such that a decrease in density
translates into a proportional decrease in
$\Delta \omega_\mathrm{T}$. The observed 35\% decrease in density across
the temperature range (Fig.\,\ref{Fig:generic}\,a) would therefore
correspond to a similar decrease in $\Delta \omega_\mathrm{T}$, which is
reasonably consistent with the measured reduction of
$\approx 30\%$ in $\Delta \omega_\mathrm{T}$ (Fig.\,\ref{Fig:Domega}\,b). A direct comparison between
$\Delta \omega_\mathrm{T}$ and $\rho$
(Fig.\,\ref{Fig:linear_dependency}) also suggests an approximately
linear relationship between the two quantities. This simple scaling should,
however, be treated with caution, because $\langle r_{ij}^{-6} \rangle$ is sensitive
to the detailed shape of the pair distribution function and cannot be reduced
to a simple function of a single inter-particle distance.

We now compare the linewidths obtained from the AA and UAr
trajectories. The intramolecular linewidth,
$\Delta \omega_\mathrm{R}$, measured from the UAr model is systematically
higher than that from AA (Fig.\,\ref{Fig:Domega}\,a). This difference can
be understood by examining the intramolecular RDFs, which reveal
markedly different inter-spin distance distributions between the AA and
UAr trajectories, including shifted peak positions
(Fig.\,\ref{Fig:RDF}\,a). Since the linewidth depends on the
inter-spin distances as $\sqrt{\langle r^{-6} \rangle}$
[Eq.\,\eqref{second-moment}], even small changes in the positions and/or
widths of these RDF peaks can significantly affect the measured
$\Delta \omega_\mathrm{R}$.

Similarly to $\Delta \omega_\mathrm{R}$, $\Delta \omega_\mathrm{T}$ measured from the UAr model is
systematically higher than that from AA, except at the highest temperature
(Fig.\,\ref{Fig:Domega}\,b). This difference is again consistent with the
intermolecular RDFs, which reveal short intermolecular H-H distances in
UAr that are markedly less pronounced in AA (see $g_\text{T}$ for
$r < 2\,\mathrm{\AA{}}$, Fig.\,\ref{Fig:RDF}\,c). Since
$\Delta \omega_\mathrm{T}^2 \propto \langle r_{ij}^{-6} \rangle$, the higher population of short inter-spin distances in UAr likely leads to the
larger values of $\Delta \omega_\mathrm{T}$. The discrepancy between AA
and UAr becomes less pronounced at higher temperatures, consistent with
the better agreement between AA and UAr radial distribution functions at
300\,K (Fig.\,\ref{Fig:RDF}\,d). The origin of the non-monotonic behavior
of $\Delta \omega_\mathrm{R}$ and $\Delta \omega_\mathrm{T}$ in the UAr trajectories
remains unclear at this stage.

Finally, systematic differences are observed between the original AA
and reconstructed AAr trajectories, with AAr yielding slightly lower values of
$\Delta \omega_\mathrm{R}$ (about $1$--$2\,\%$,
Fig.\,\ref{Fig:Domega}\,c) and slightly higher values of
$\Delta \omega_\mathrm{T}$ (about $2\,\%$,
Fig.\,\ref{Fig:Domega}\,d). These differences are consistent with
the changes observed in the intra- and intermolecular RDFs introduced by the
reconstruction protocol. In particular, the intramolecular RDF of AAr exhibits
sharper peaks, indicative of a narrower distribution of short-range
conformations, which is consistent with the decrease in
$\Delta \omega_\mathrm{R}$, as will be discussed further in the Discussion section.
Conversely, the intermolecular RDF shows a slight
overpopulation of short intermolecular distances (Fig.\,\ref{Fig:RDF}), which
we attribute to an artefact of the reconstruction procedure that does not
explicitly enforce intermolecular excluded-volume interactions. This leads to
an increase in $\Delta \omega_\mathrm{T}$ due to the enhanced contribution of
short-range configurations in $\langle r^{-6} \rangle$.

To quantify the effect of a narrowing of the distance distribution on the dipolar linewidth,
we analyze the intramolecular radial distribution function (RDF) within the
interval $[1.5, 2.0]$\,\AA{}, corresponding to the first bond peak. Doing so,
we isolate the contribution from the first neighbors and neglect contributions from
longer-range intermolecular structure. In this regime, the distribution is
well approximated by a Gaussian characterized by a mean bond length
$r_0 \approx 1.75$\,\AA{} and an effective width $\sigma$ (Fig.~\ref{Fig:RDFc}).
The width extracted from AA trajectory increases from
$0.025$ to $0.045$\,\AA{} with temperature, whereas it is strongly suppressed in the
reconstructed trajectories (AAr), where $\sigma \approx 0$.

This reduction in bond-length fluctuations directly affects the dipolar linewidth,
which scales as $\Delta \omega \propto \sqrt{\langle r^{-6} \rangle}$. Using a
second-order Taylor expansion of the first RDF peak (see SI for details), the
dipolar average of a Gaussian peak of mean $r_0$ and width $\sigma$ reads
\begin{equation}
\nonumber
\langle r^{-6} \rangle \approx r_0^{-6} \left( 1 + 21 \frac{\sigma^2}{r_0^2} \right),
\end{equation}
showing that thermal bond-length fluctuations systematically increase the
effective dipolar coupling. The ratio between reconstructed (AAr) and
original (AA) linewidths can therefore be estimated as
\begin{equation}
\frac{\Delta\omega_{\mathrm{AAr}}}{\Delta\omega_{\mathrm{AA}}}
\approx \left(\frac{r_{0,\mathrm{AA}}}{r_{0,\mathrm{AAr}}}
\right)^3
\left[1+10.5\left(\frac{\sigma_{\mathrm{AAr}}^2}{r_{0,\mathrm{AAr}}^2}-
\frac{\sigma_{\mathrm{AA}}^2}{r_{0,\mathrm{AA}}^2}
\right)
\right],
\label{eq:domega_ratio}
\end{equation}
where $r_0$ and $\sigma$ are the position and width of the first intramolecular
RDF peak. Since the reconstruction suppresses bond-length fluctuations,
$\sigma_{\mathrm{AAr}} \approx 0$, while the peak position shifts by less than
$\sim 0.01$\,\AA{}. The agreement between
Eq.~\eqref{eq:domega_ratio} and the MD simulations is excellent
(Fig.~\ref{Fig:Domega},c). This rationalizes that our reverse coarse-graining
method, by narrowing the first peak of the RDF and slightly shifting its
position, leads to a systematic reduction of the intramolecular $\Delta \omega$.

\subsection{Dynamical analysis}

\begin{figure}
\centering
\includegraphics[width=\linewidth]{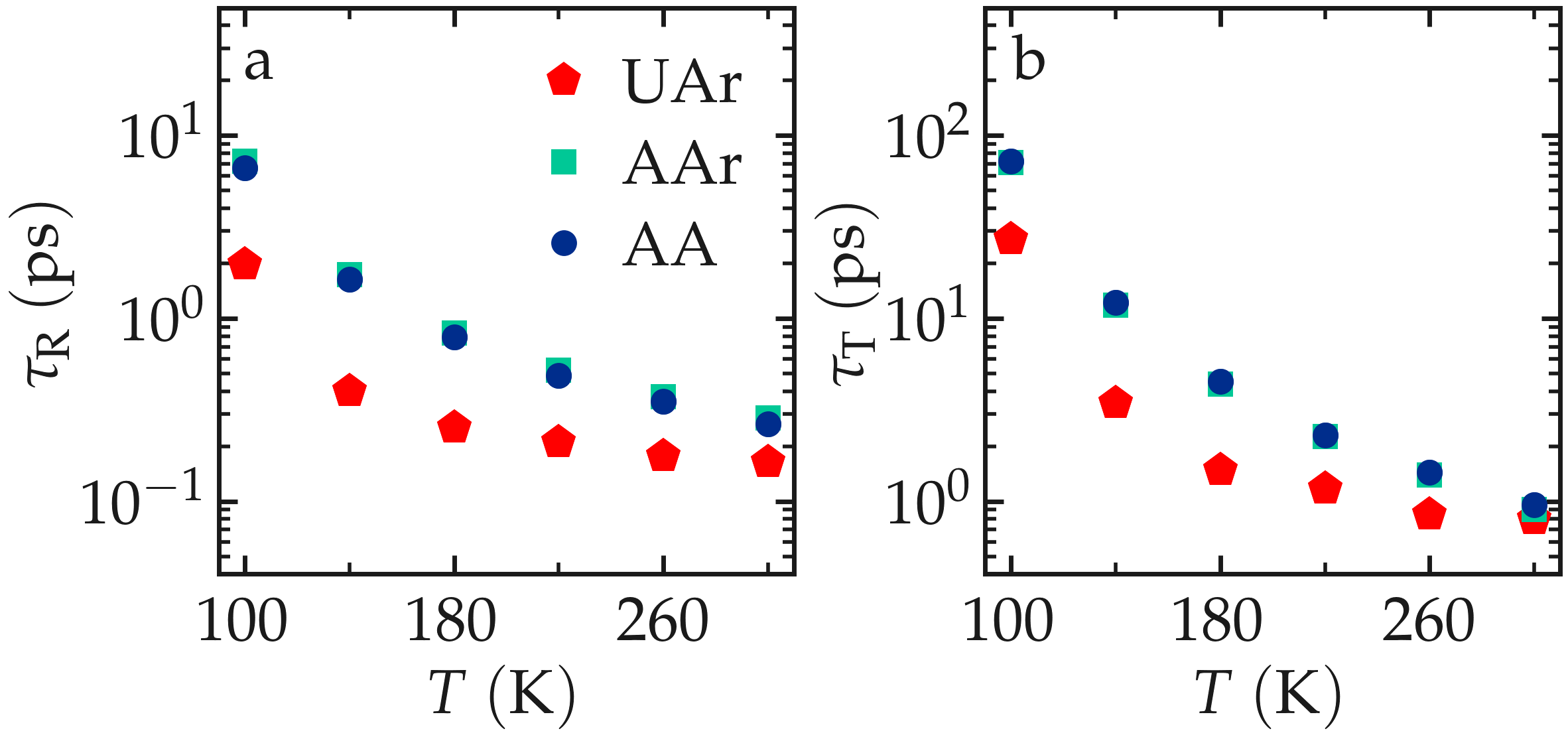}
\caption{
a)~Intramolecular correlation time, $\tau_\text{R}$, as a function of the
temperature $T$ from AA (blue disks), AAr (cyan squares), and UAr (red pentagons)
trajectories.
b)~Intermolecular correlation time, $\tau_\text{T}$, as a function of $T$.}
\label{Fig:tau}
\end{figure}

\noindent In addition to their structural dependence, NMR relaxation
properties are influenced by the system dynamics [Eq.\,\eqref{eq:R1Dwtau}].
To explore these dynamical aspects, we evaluated both the intramolecular
($\tau_\mathrm{R}$) and intermolecular ($\tau_\mathrm{T}$) correlation times
using Eq.\,\eqref{eq:tau}. The results reveal a pronounced decrease in both
$\tau_\mathrm{R}$ and $\tau_\mathrm{T}$ with increasing temperature $T$
(Fig.\,\ref{Fig:tau}), reflecting the expected increase in molecular motion
at higher temperatures. Across the range from $T = 100$\,K to $300$\,K,
$\tau_\mathrm{R}$ from the AA model decreases by a factor of about 25, and $\tau_\mathrm{T}$
by a factor of about 60. This is consistent with the factor of 100 increase
in the self-diffusion coefficient $D_\mathrm{s}$, which can be associated with
translational motion and therefore $\tau_\text{T}$.
It is also consistent with the factor of 18 increase in $D_\mathrm{rot}$,
which is linked to rotational motion (Fig.\,\ref{Fig:generic}).
Note, however, that this comparison is only qualitative: whereas $D_\mathrm{s}$
and $D_\mathrm{rot}$ characterize the long-time diffusive regime,
$\tau_\mathrm{R}$ and $\tau_\mathrm{T}$ are microscopic correlation times.

The results obtained using the UA model show that both $\tau_\mathrm{T}$ and
$\tau_\mathrm{R}$ are systematically smaller than in AA
(Fig.\,\ref{Fig:tau}). This indicates faster translational and rotational motion
in the UA model, which is consistent with the previously observed self-diffusion
and rotational diffusion coefficients (Fig.\,\ref{Fig:generic}\,c,d).
Interestingly, the largest relative differences in $\tau$ between AA and UA are observed
at intermediate temperatures, whereas the self-diffusion and rotational
diffusion coefficients show the largest deviations in the low-temperature limit (Fig.\,\ref{Fig:generic}).

Finally, AAr trajectories consistently yield slightly larger values of
$\tau_\mathrm{R}$ than AA (about $5$--$10\,\%$,
Fig.\,\ref{Fig:sensitivity}\,c), together with slightly smaller values
of $\tau_\mathrm{T}$ (about $2$--$5\,\%$,
Fig.\,\ref{Fig:sensitivity}\,d). These differences may partly reflect the
structural changes introduced by the reconstruction procedure, which produce
subtle modifications of the correlation functions
(Fig.\,\ref{Fig:correlation}) and consequently affect the extracted
correlation times. Since $\tau$ is defined as the integral of the normalized
correlation function [Eq.\,\eqref{eq:tau}], even small changes in either the
amplitude or the shape of the correlation function can lead to measurable
differences in $\tau$. For example, if the time integral
$\int_0^\infty G_{\mathrm{R}}(t)\,\mathrm{d}t$ remained approximately unchanged,
the measured $2\,\%$ reduction in $G_{\mathrm{R}}(0)$ would account for a
$2\,\%$ increase in $\tau_{\mathrm{R}}$ [Eq.\,\eqref{eq:tau}]. In practice,
however, the correlation functions also exhibit small differences at longer
times (Fig.\,\ref{Fig:correlation}), indicating that changes in both the
initial amplitude and the long-time decay could contribute to the observed variation
in $\tau$.

\section{Discussion}

\noindent Overall, our results indicate that the reverse coarse-graining protocol has a
modest impact on the measured NMR quantities, which can be characterized through
the linewidth $\Delta\omega$, reflecting structural contributions, and the
characteristic correlation time $\tau$, reflecting dynamical contributions.
Both effects arise from modifications of the local interatomic geometry during
reconstruction. In the present case of propane, the maximum structural
deviations between the original AA and reconstructed AAr trajectories are about
$1 - 2\,\%$ for the intramolecular linewidth
$\Delta\omega_\mathrm{R}$ and about $2\,\%$ for the intermolecular linewidth
$\Delta\omega_\mathrm{T}$ (Fig.~\ref{Fig:sensitivity}).
The corresponding changes in the correlation times are approximately
$5-10\,\%$ for $\tau_\mathrm{R}$ and $2-5\,\%$ for
$\tau_\mathrm{T}$.

Interestingly, the structural and dynamical changes tend to occur in opposite
directions. Structurally, the reconstruction slightly reduces $\Delta\omega_\mathrm{R}$
(suppression of bond-length fluctuations plus a small shift of the first RDF peak)
while increasing $\Delta\omega_\mathrm{T}$. Dynamically, it increases $\tau_\mathrm{R}$
and decreases $\tau_\mathrm{T}$, a behavior that is likely associated with the
corresponding reduction of the short-time correlation amplitude
$G_\mathrm{R}(0)$ and the increase of $G_\mathrm{T}(0)$, as defined in Eq.~\eqref{eq:tau}.
Since the reconstruction primarily modifies the local molecular geometry, its largest impact is expected
at short times, making this opposite trend physically plausible. Moreover, the
structural errors themselves have opposite signs for the intra- and
intermolecular contributions, leading to a partial cancellation in the total
relaxation rate $R_1$. Consequently, the agreement between AA and AAr is
considerably better for the total relaxation rate than for the individual
components $R_{1,\mathrm{R}}$ and $R_{1,\mathrm{T}}$, where this cancellation
does not occur (Fig.~\ref{Fig:R1vsT}\,a,c,d).

The reconstruction procedure affects intra- and intermolecular structure in
opposite ways. Intramolecularly, AAr yields sharper RDF peaks than AA, since
hydrogen atoms are placed at their equilibrium positions in every frame,
narrowing the distance distribution and lowering $\Delta\omega_\mathrm{R}$
(Fig.~\ref{Fig:RDF}\,a-b). Intermolecularly, the effect of reconstruction is
different: because hydrogen reconstruction is performed independently for each
molecule without enforcing excluded-volume constraints between neighboring
molecules, short intermolecular distances ($r < 2\,\mathrm{\AA}$) are slightly
overpopulated in AAr compared to AA, leading to increased values of $\Delta\omega_\mathrm{T}$ (Fig.~\ref{Fig:RDF}\,c-d).
This sensitivity arises because $\Delta\omega_\mathrm{T}^2 \propto \langle r^{-6} \rangle$
is dominated by short-range contributions.

So far, we have focused on the error introduced by the reconstruction procedure
itself. We now turn to the differences between the underlying AA and UA models. At the
lowest temperature, results from the UA model underestimate $R_1$ by about a factor of two relative to
the AA model, and overestimates the linewidths by about 10\,\%, while the two systems nearly
coincide at $T = 300$\,K. One of the most significant discrepancies between AA and UA lies in
their dynamical behaviour, with the UA model exhibiting faster translational and rotational motions
than the AA model, which is consistent with the faster dynamics generally reported for united-atom
models~\cite{padding02a, fritz11a}. Importantly, AA should not be regarded as the
more realistic model here: the UA model reproduces the reference density of
propane most accurately (Fig.\,\ref{Fig:generic}\,a), and both models deviate from the
experimental $R_1$ at room temperature by a factor of about two (although experimental
and numerical values are not obtained at the same Larmor frequencies). We therefore
interpret the AA--UAr difference as a model sensitivity of $R_1$ rather than
as an error of the UA description.

Our analysis showcases the broader
value of NMR relaxation as a diagnostic tool for model validation. In particular,
decomposed NMR relaxation rates provide a physically transparent
test of coarse-grained model fidelity, since $R_1$ simultaneously encodes short-range
structural information (through $\Delta \omega_\mathrm{T}$ and $\Delta \omega_\mathrm{R}$)
and dynamical information across multiple timescales (through $\tau_\mathrm{T}$ and $\tau_\mathrm{R}$).
As a result, $R_1$ is sensitive to coupled structure-dynamics effects that are often
not explicitly constrained during force-field parameterization, making it a powerful
observable for discriminating between competing models.

Independent of the model comparison, the temperature dependence of liquid
propane itself is also instructive.
With increasing temperature, liquid propane exhibits a transition from an
intermolecular-dominated regime of relaxation to an intramolecular-dominated one.
This behaviour can be partly attributed to the decrease in $\Delta \omega_\text{T}$,
which follows the reduction in fluid density. Since $\Delta \omega_\text{R}$ remains
relatively constant over the temperature range, the translational contribution
becomes progressively less significant at higher temperatures. This trend is further
reinforced by the faster decrease of the translational correlation time
$\tau_\text{T}$ compared to the rotational correlation time $\tau_\text{R}$.

In particular, as the temperature increases from 100 to 300\,K, the rotational
correlation time decreases by a factor of $\sim 25$, whereas the translational
correlation time decreases by a factor of $\sim 60$. At the same time, the translational
$\Delta \omega_\mathrm{T}$ decreases by approximately $30\%$, while
$\Delta \omega_\mathrm{R}$ remains quasi-constant. Using $R_1 \sim \frac{10}{3} \Delta\omega^2 \tau$ (Eq.\,\eqref{eq:R1Dwtau}), the relative
contributions of structure and dynamics can be estimated:
For the rotational contribution, the change in $R_{1,\mathrm{R}}$ is almost entirely
driven by dynamics. For the translational contribution, both effects act cooperatively:
$\tau_\mathrm{T}$ decreases by a factor of $\sim 60$, while
$\Delta\omega_\mathrm{T}$ decreases to approximately $0.7$ of its original value,
and $\Delta\omega_\mathrm{T}^2$ induces an additional factor of 1/2 on $R_{1,\mathrm{T}}$.

Finally, some possible caveats of the reconstruction protocol must be considered.
When performing reverse coarse-graining, it is important to avoid introducing
unphysical motions. Propane was selected in this study due to its distinct V-shaped,
non-linear geometry, which allows the hydrogen positions to be accurately reconstructed
from the carbon backbone. The reconstruction is therefore rigid:
methyl rotation is frozen by construction, and only the C--C bond length and the
$\beta-$angle retain their thermal fluctuations. In contrast, molecules such as methane or ethane
present a greater challenge. In these cases, the hydrogen positions cannot be
uniquely determined from the carbon backbone alone due to degeneracies arising
from molecular symmetry. As a result, the reverse coarse-graining protocol
may introduce spurious rotations between consecutive frames. These artificial rotations
can affect the correlation functions $G_\text{R}(t)$ and $G_\text{T}(t)$ and, consequently,
modify the resulting NMR relaxation times. For larger and more complex molecules than propane,
a different issue may arise in the form of a greater error introduced by the reverse coarse-graining protocol, particularly
for models with a level of coarse-graining much greater than the present UA model.

\section{Conclusion}

\noindent We have investigated the impact of reverse coarse-graining
on the structural and dynamical properties of propane, with a particular focus
on NMR relaxation rates, $R_1$. Our results demonstrate that the reverse
coarse-graining protocol introduces some discrepancies in structural quantities,
such as the linewidths $\Delta \omega_\text{R}$ and $\Delta \omega_\text{T}$, as
well as in the correlation times $\tau_\mathrm{R}$ and $\tau_\mathrm{T}$.
However, these discrepancies remain within a few percent and lead to an overall error in $R_1$ of at most
about $5\%$. This small error in the total $R_1$ results from a partial
cancellation between the intramolecular and intermolecular contributions,
which individually deviate by up to $\sim 15\%$ ($R_{1,\mathrm{R}}$ at 100\,K);
such cancellation is not guaranteed for larger or more complex systems.
Importantly, the errors in $\Delta \omega_\text{R}$ and
$\Delta \omega_\text{T}$ counterbalance each other, which explains the good
agreement in $R_1$ between the original AA and the reconstructed AAr
trajectories. Beyond the reconstruction error, the comparison between AA
and UA reveals a model sensitivity of $R_1$ of up to a factor of two
at low temperature, which reflects in part the faster
dynamics of the UA model. Overall, our findings indicate that for
propane, the reverse coarse-graining approach is a valid method for
reconstructing atomic-level details from coarse-grained simulations.
Nevertheless, future studies should be conducted to check the validity of the
approach for larger molecules, for which the error on the atom positions
introduced by the reverse coarse-graining protocol is expected to be larger.
In particular, it remains to be seen whether more sophisticated backmapping approaches, such
as advanced numerical or machine learning techniques~\cite{rzepiela10a, rzepiela11a, an20a, li20a},
can lead to accurate relaxation rate calculations.

\section*{Acknowledgments}

\noindent S.G. acknowledges funding from the European Union's Horizon 2020
research and innovation programme under the Marie Skłodowska-Curie grant
agreement N$^\circ\;101065060$, as well as from ANR under grant
ANR-24-CE06-5671 (MicroSep). We thank the Deutsche Forschungsgemeinschaft
(DFG, German Research Foundation) for funding this project Number
327154368 - SFB 1313. D.B. and C.H. acknowledge the German Research
Foundation (DFG) for funding within the Research Unit FOR2811 ``Adaptive
Polymer Gels with Model Network Structure'' under grant 423791428 along
with grant 397384169 (TP7), as well as additional funding under grant
Nos.~268449726.
A.S. and C.H. acknowledge funding from the DFG under
Germany's Excellence Strategy-EXC 2075-390740016 and support by the
Stuttgart Center for Simulation Science (SimTech).
The authors acknowledge support by the High Performance and Cloud
Computing Group at the Zentrum für Datenverarbeitung of the University
of Tübingen, the state of Baden-Württemberg through bwHPC and the
German Research Foundation (DFG) for funding under "Project number
455787709" (bwForCluster BinAC 2), and the Compute
Cluster grant no. INST 41/1148-1 Holm 492175459.

\section*{Data Availability Statement}

\noindent GROMACS inputs, topology files, and force field parameters are
openly available in a DaRUS repository
\href{https://darus.uni-stuttgart.de/dataset.xhtml?persistentId=doi:10.18419/darus-4494}{https://darus.uni-stuttgart.de/dataset.xhtml?persistentId=doi:10.18419/darus-4494}.
The Python scripts used for the 
reverse coarse-graining protocol are provided as well~\cite{darus-4494_2024}.

\bibliographystyle{ieeetr}
\bibliography{icp,additional}

\clearpage
\onecolumngrid
\setcounter{section}{0}
\setcounter{subsection}{0}
\setcounter{figure}{0}
\setcounter{table}{0}
\setcounter{equation}{0}
\renewcommand{\thefigure}{S\arabic{figure}}
\renewcommand{\thetable}{S\arabic{table}}
\renewcommand{\theequation}{S\arabic{equation}}

\begin{center}
\Large
Supplemental information: \\
Impact of reverse coarse-graining on $^1$H-NMR relaxation rates: \\
Insights from a united-atom model of propane
\end{center}
\vspace{1.5em}

\author{Simon Gravelle$^*$}
\affiliation{Univ. Grenoble Alpes, CNRS, LIPhy, 38000 Grenoble, France}
\email{simon.gravelle@cnrs.fr}

\author{David Beyer}
\affiliation{Institute for Computational Physics, University of Stuttgart, 70569 Stuttgart, Germany}
\affiliation{Present Address: Department of Theoretical and Computational Biophysics, Max Planck Institute for Multidisciplinary Sciences, D-37077 Göttingen, Germany}

\author{Mariano Brito}
\affiliation{Institute for Computational Physics, University of Stuttgart, 70569 Stuttgart, Germany}

\author{Alexander Schlaich}
\affiliation{Stuttgart Center for Simulation Science (SC SimTech), University of Stuttgart, 70569 Stuttgart, Germany}
\affiliation{Institute for Computational Physics, University of Stuttgart, 70569 Stuttgart, Germany}
\affiliation{Institute for Physics of Functional Materials, Hamburg University of Technology, 21073 Hamburg, Germany}

\author{Christian Holm}
\affiliation{Institute for Computational Physics, University of Stuttgart, 70569 Stuttgart, Germany}

\date{\today}

\maketitle

\section{Reverse coarse-graining}

\noindent Considering the difference vectors between the carbon positions
${\bf R}_1={\bf R}_\mathrm{C2}-{\bf R}_\mathrm{C1}$,
${\bf R}_2={\bf R}_\mathrm{C2}-{\bf R}_\mathrm{C3}$ and
${\bf R}_3= {\bf R}_1 - {\bf R}_2$, the position of the hydrogen atoms of the
middle carbon, ${\bf s}_4$ and ${\bf s}_5$ are given by:
\begin{equation}
	{\bf R}_\mathrm{ref}={\bf R}_1-{\bf R}_1\cdot{\bf R}_3\frac{{\bf R}_3}{R_3^2},
\end{equation}

\begin{equation}
	A = s R_\mathrm{ref} \cos\left(\frac{\alpha}{2}\right),
\end{equation}
with $s$ and $\alpha$ indicated in the main text;
\begin{equation}
	t_1 = A \left(- R_{3x} R_{3y} R_{\mathrm{ref},y} + R_{3y}^{2} R_{\mathrm{ref},x} + R_{3z} \left(- R_{3x} R_{\mathrm{ref},z} + R_{3z} R_{\mathrm{ref},x}\right)\right) ,
\end{equation}

\begin{eqnarray}
	t_2 =- A^{2} \left(R_{3x}^{2} + R_{3y}^{2} + R_{3z}^{2}\right) + s^{2} \left(R_{3x}^{2} \left(R_{\mathrm{ref},y}^{2} + R_{\mathrm{ref},z}^{2}\right) - 2 R_{3x} R_{3z} 
	R_{\mathrm{ref},x} R_{\mathrm{ref},z} + R_{3y}^{2} \left(R_{\mathrm{ref},x}^{2} + R_{\mathrm{ref},z}^{2}\right) \right. \nonumber\\
	\left.- 2 R_{3y} R_{\mathrm{ref},y} \left(R_{3x} R_{\mathrm{ref},x} + 
	R_{3z} R_{\mathrm{ref},z}\right) + R_{3z}^{2} \left(R_{\mathrm{ref},x}^{2} + R_{\mathrm{ref},y}^{2}\right)\right),
\end{eqnarray}

\begin{equation}
	t_3 = \sqrt{\frac{t_2}{\left(- R_{3y} R_{\mathrm{ref},z} + R_{3z} R_{\mathrm{ref},y}\right)^{2}}},
\end{equation}

\begin{equation}
	t_4 = R_{3x}^{2} \left(R_{\mathrm{ref},y}^{2} + R_{\mathrm{ref},z}^{2}\right) - 2 R_{3x} R_{3z} R_{\mathrm{ref},x} 
	R_{\mathrm{ref},z} + R_{3y}^{2} \left(R_{\mathrm{ref},x}^{2} + R_{\mathrm{ref},z}^{2}\right) - 2 R_{3y} R_{\mathrm{ref},y} \left(R_{3x} R_{\mathrm{ref},x} + R_{3z} R_{\mathrm{ref},z}\right) + 
	R_{3z}^{2} \left(R_{\mathrm{ref},x}^{2} + R_{\mathrm{ref},y}^{2}\right),
\end{equation}

\begin{eqnarray}
	s_{3x}'=\frac{t_1- t_3\left(- R_{3y} R_{\mathrm{ref},z} + R_{3z} R_{\mathrm{ref},y}\right)^{2}}{t_4},
\end{eqnarray}

\begin{equation}
	s_{3y}'=\frac{- A R_{3z} - R_{3x} R_{\mathrm{ref},z} s_{3x}' + R_{3z} R_{\mathrm{ref},x} s_{3x}'}{R_{3y} R_{\mathrm{ref},z} - R_{3z} R_{\mathrm{ref},y}},
\end{equation}

\begin{equation}
	s_{3z}'=\frac{A - R_{\mathrm{ref},x} s_{3x}' - \frac{R_{\mathrm{ref},y} \left(- A R_{3z} - R_{3x} R_{\mathrm{ref},z} s_{3x}' + R_{3z} R_{\mathrm{ref},x} s_{3x}'\right)}{R_{3y} R_{\mathrm{ref},z} - R_{3z} R_{\mathrm{ref},y}}}{R_{\mathrm{ref},z}},
\end{equation}

\begin{equation}
	s_{5x}'=\frac{t_1 + t_3 \left(- R_{3y} R_{\mathrm{ref},z} + R_{3z} R_{\mathrm{ref},y}\right)^{2}}{t_4},
\end{equation}

\begin{equation}
	s_{5y}'=\frac{- A R_{3z} - R_{3x} R_{\mathrm{ref},z} s_{5x}' + R_{3z} R_{\mathrm{ref},x} s_{5x}'}{R_{3y} R_{\mathrm{ref},z} - R_{3z} R_{\mathrm{ref},y}},
\end{equation}

\begin{equation}
	s_{5z}'=\frac{A - R_{\mathrm{ref},x} s_{5x}' - \frac{R_{\mathrm{ref},y} \left(- A R_{3z} - R_{3x} R_{\mathrm{ref},z} s_{5x}' + R_{3z} R_{\mathrm{ref},x} s_{5x}'\right)}{R_{3y} R_{\mathrm{ref},z} - R_{3z} R_{\mathrm{ref},y}}}{R_{\mathrm{ref},z}},
\end{equation}
obtaining finally
\begin{equation}
	{\bf s}_4 = {\bf R}_{\mathrm{C}_2} + s_{3x}' {\bf i} + s_{3y}' {\bf j} + s_{3z}' {\bf k}
\end{equation}
and
\begin{equation}
	{\bf s}_5 = {\bf R}_{\mathrm{C}_2} + s_{5x}' {\bf i} + s_{5y}' {\bf j} + s_{5z}' {\bf k}.
\end{equation}

Regarding the position of the hydrogen atoms of a side carbon, in this case for C1, we obtain:
\begin{equation}
	B = s R_1 \cos\left(\delta\right),
\end{equation}

\begin{equation}
	C = s^2 \cos\left(\gamma\right),
\end{equation}
with $\delta$ and $\gamma$ indicated in the main text;
\begin{equation}
	t_5 = \left(- B^{2} + s^{2} \left(R_{1x}^{2} + R_{1y}^{2} + R_{1z}^{2}\right)\right) \left(R_{1x}^{2} \left(R_{2y}^{2} + R_{2z}^{2}\right) - 2 R_{1x} R_{1z} R_{2x} R_{2z} + R_{1y}^{2} \left(R_{2x}^{2} + R_{2z}^{2}\right) - 2 R_{1y} R_{2y} \left(R_{1x} R_{2x} + R_{1z} R_{2z}\right) + R_{1z}^{2} \left(R_{2x}^{2} + R_{2y}^{2}\right)\right),
\end{equation}

\begin{equation}
	t_6 = \sqrt{\frac{t_5}{\left(- R_{1x} R_{1y} R_{2y} + R_{1y}^{2} R_{2x} + R_{1z} \left(- R_{1x} R_{2z} + R_{1z} R_{2x}\right)\right)^{2}}},
\end{equation}

\begin{equation}
	s_{1x}'=\frac{B R_{1x}}{R_{1x}^{2} + R_{1y}^{2} + R_{1z}^{2}} + \frac{B^{2} - s^{2} \left(R_{1x}^{2} + R_{1y}^{2} + R_{1z}^{2}\right)}{t_6 \left(R_{1x}^{2} + R_{1y}^{2} + R_{1z}^{2}\right)},
\end{equation}
or
\begin{equation}
	s_{1x}'=\frac{B R_{1x}}{R_{1x}^{2} + R_{1y}^{2} + R_{1z}^{2}} + \frac{- B^{2} + s^{2} \left(R_{1x}^{2} + R_{1y}^{2} + R_{1z}^{2}\right)}{t_6 \left(R_{1x}^{2} + R_{1y}^{2} + R_{1z}^{2}\right)}.
\end{equation}
We take the solution that produces a hydrogen position that is farther from the opposite edge carbon.

\begin{equation}
	s_{1y}'=\frac{- B R_{1x} R_{2y} + B R_{1y} R_{2x} + R_{1x}^{2} R_{2y} s_{1x}' - R_{1x} R_{1y} R_{2x} s_{1x}' - R_{1y} R_{1z} R_{2z} s_{1x}' + R_{1z}^{2} R_{2y} s_{1x}'}{- R_{1x} R_{1y} R_{2y} - R_{1x} R_{1z} R_{2z} + R_{1y}^{2} R_{2x} + R_{1z}^{2} R_{2x}},
\end{equation}

\begin{equation}
	s_{1z}'=\frac{B - R_{1x} s_{1x}' - R_{1y} s_{1y}'}{R_{1z}},
\end{equation}

\begin{equation}
	t_7 = B \left(R_{1x} \left(s_{1y}'^{2} + s_{1z}'^{2}\right) - R_{1y} s_{1x}' s_{1y}' - R_{1z} s_{1x}' s_{1z}'\right) + C \left(- R_{1x} R_{1y} s_{1y}' + R_{1y}^{2} s_{1x}' + R_{1z} \left(- R_{1x} s_{1z}' + R_{1z} s_{1x}'\right)\right),
\end{equation}

\begin{eqnarray}
	t_8 = - B^{2} \left(s_{1x}'^{2} + s_{1y}'^{2} + s_{1z}'^{2}\right) + 2 B C \left(R_{1x} s_{1x}' + R_{1y} s_{1y}' + R_{1z} s_{1z}'\right) - C^{2} \left(R_{1x}^{2} + R_{1y}^{2} + R_{1z}^{2}\right) \nonumber\\
	+ s^{2} \left(R_{1x}^{2} \left(s_{1y}'^{2} + s_{1z}'^{2}\right) - 2 R_{1x} R_{1z} s_{1x}' s_{1z}' + R_{1y}^{2} \left(s_{1x}'^{2} + s_{1z}'^{2}\right) - 2 R_{1y} s_{1y}' \left(R_{1x} s_{1x}' + R_{1z} s_{1z}'\right) + R_{1z}^{2} \left(s_{1x}'^{2} + s_{1y}'^{2}\right)\right),
\end{eqnarray}

\begin{equation}
	t_9 = \sqrt{\frac{t_8}{\left(- R_{1y} s_{1z}' + R_{1z} s_{1y}'\right)^{2}}},
\end{equation}

\begin{equation}
	t_{10} = R_{1x}^{2} \left(s_{1y}'^{2} + s_{1z}'^{2}\right) - 2 R_{1x} R_{1z} s_{1x}' s_{1z}' + R_{1y}^{2} \left(s_{1x}'^{2} + s_{1z}'^{2}\right) - 2 R_{1y} s_{1y}' \left(R_{1x} s_{1x}' + R_{1z} s_{1z}'\right) + R_{1z}^{2} \left(s_{1x}'^{2} + s_{1y}'^{2}\right),
\end{equation}

\begin{equation}
	s_{2x}'= \frac{t_7 - t_9 \left(- R_{1y} s_{1z}' + R_{1z} s_{1y}'\right)^{2}}{t_{10}},
\end{equation}

\begin{equation}
	s_{2y}'= \frac{- B s_{1z}' + C R_{1z} + R_{1x} s_{2x}' s_{1z}' - R_{1z} s_{2x}' s_{1x}'}{- R_{1y} s_{1z}' + R_{1z} s_{1y}'},
\end{equation}

\begin{equation}
	s_{2z}'= \frac{B - R_{1x} s_{2x}' - R_{1y} s_{2y}'}{R_{1z}},
\end{equation}

\begin{equation}
	s_{3x}'= \frac{t_7 + t_9 \left(- R_{1y} s_{1z}' + R_{1z} s_{1y}'\right)^{2}}{t_{10}},
\end{equation}

\begin{equation}
	s_{3y}'= \frac{- B s_{1z}' + C R_{1z} + R_{1x} s_{1z}' s_{3x}' - R_{1z} s_{1x}' s_{3x}'}{- R_{1y} s_{1z}' + R_{1z} s_{1y}'},
\end{equation}

\begin{equation}
	s_{3z}'=\frac{B - R_{1x} s_{3x}' - R_{1y} s_{3y}'}{R_{1z}},
\end{equation}

finally obtaining
\begin{equation}
	{\bf s}_1 = {\bf R}_{\mathrm{Cside}} + s_{1x}' {\bf i} + s_{1y}' {\bf j} + s_{1z}' {\bf k},
\end{equation}

\begin{equation}
	{\bf s}_2 = {\bf R}_{\mathrm{Cside}} + s_{2x}' {\bf i} + s_{2y}' {\bf j} + s_{2z}' {\bf k},
\end{equation}

\begin{equation}
	{\bf s}_3 = {\bf R}_{\mathrm{Cside}} + s_{3x}' {\bf i} + s_{3y}' {\bf j} + s_{3z}' {\bf k}.
\end{equation}

\section{Second-order expansion of the dipolar second moment}

\begin{figure}
\centering
\includegraphics[width=0.55\linewidth]{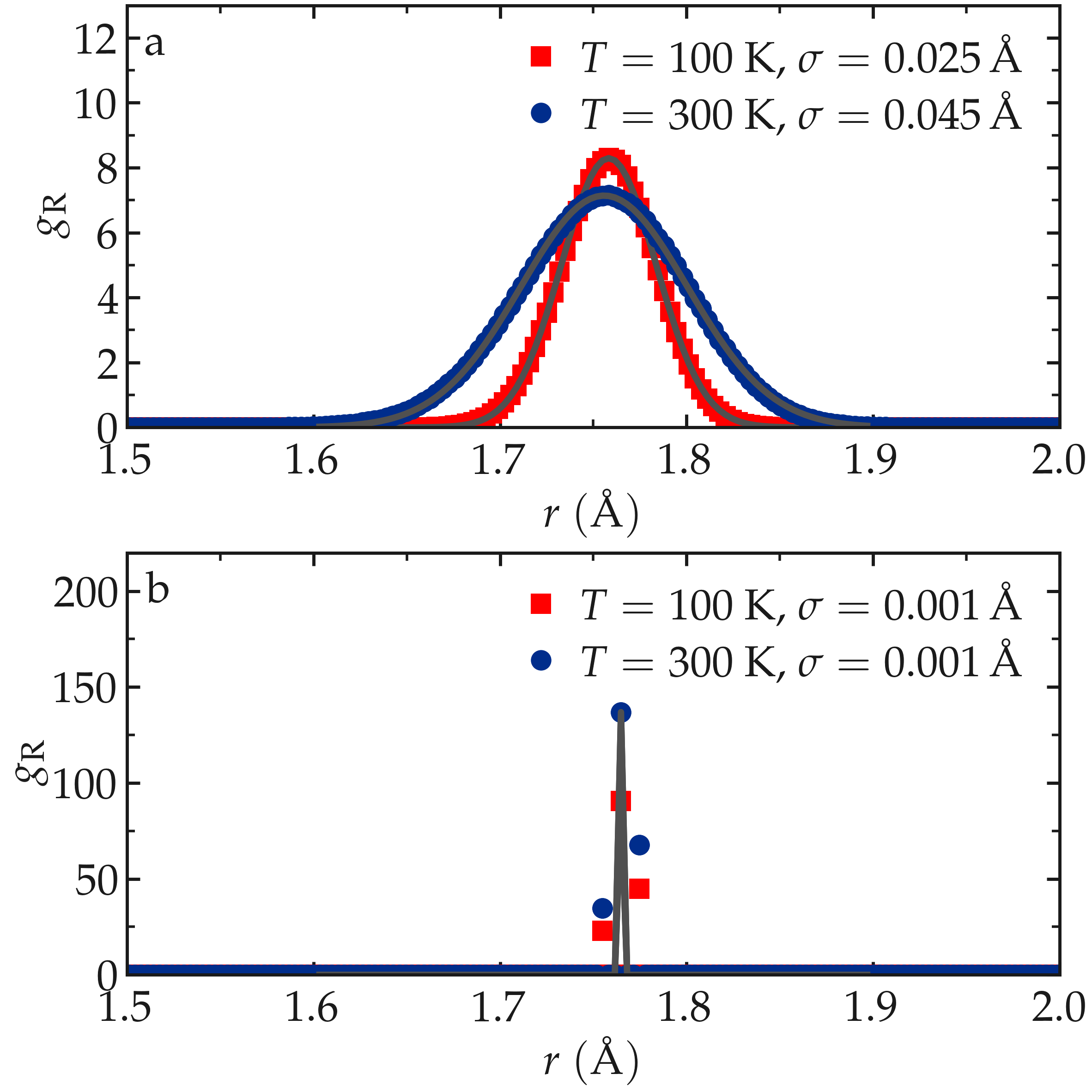}
\caption{
a) Close-up of the intramolecular radial distribution function (RDF),
$g_\mathrm{R}(r)$, between hydrogen atoms as a function of interatomic distance $r$,
computed from atomistic (AA) simulations at two temperatures. Symbols denote MD data,
while the gray line shows the Gaussian fit used to estimate the peak width $\sigma$
(as reported in the legend).
b) Corresponding intramolecular RDF $g_\mathrm{R}(r)$ obtained from the
reconstructed (AAr) trajectories under the same conditions.
}
\label{Fig:RDFc}
\end{figure}

\noindent To derive the expression for the effect of structural fluctuations on the dipolar second moment,
we analyze the intramolecular radial distribution function (RDF) within the restricted interval
$[1.5,2.0]$\,\AA{}, chosen to isolate the first bond peak. In this regime, the RDF is well
approximated by a Gaussian distribution characterized by a mean bond length
$r_0 \approx 1.75$\,\AA{} and an effective width $\sigma$, obtained from a Gaussian fit
(Fig.~\ref{Fig:RDFc}). The width extracted from AA simulations increases from
$0.025$ to $0.045$\,\AA{} with temperature, whereas it is strongly suppressed in the
reconstructed trajectories (AAr), where $\sigma \rightarrow 0$.

The dipolar second moment is governed by the nonlinear average
$\langle r^{-6} \rangle$, which determines the linewidth through
$\Delta\omega \propto \sqrt{\langle r^{-6}\rangle}$.
Assuming that the first peak dominates this average, we describe
bond-length fluctuations as $r=r_0+\delta$, with
$\langle\delta\rangle=0$ and $\langle\delta^2\rangle=\sigma^2$.
Expanding $r^{-6}$ about $r_0$ to second order gives
\begin{equation}
\langle r^{-6} \rangle\simeq r_0^{-6}\left(1+21\frac{\sigma^2}{r_0^2}\right),
\end{equation}
showing that thermal fluctuations increase the effective dipolar coupling. Using
$\Delta\omega \propto \sqrt{\langle r^{-6}\rangle}$ and expanding the square root to the
same order,
\begin{equation}
\Delta\omega\propto r_0^{-3}\left(1+10.5\frac{\sigma^2}{r_0^2}\right).
\end{equation}
The ratio of linewidths between reconstructed and all-atom trajectories therefore becomes
\begin{equation}
\frac{\Delta\omega_{\mathrm{AAr}}}{\Delta\omega_{\mathrm{AA}}}
\approx \left(\frac{r_{0,\mathrm{AA}}}{r_{0,\mathrm{AAr}}}
\right)^3
\left[1+10.5\left(\frac{\sigma_{\mathrm{AAr}}^2}{r_{0,\mathrm{AAr}}^2}-
\frac{\sigma_{\mathrm{AA}}^2}{r_{0,\mathrm{AA}}^2}
\right)
\right],
\end{equation}
where terms beyond second order in the relative bond-length fluctuations have been neglected.
This expression shows that the suppression
of thermal bond-length fluctuations leads to a reduced linewidth.

\clearpage
\section{Tables and figures}

\begin{table}[h]
\centering
\begin{tabular}{ccccc}
\hline
$T$ (K) & Duration (ns) & $f_0$ (MHz) & Traj. save frequency (ps) & $\tau_\text{T}$ (ps) \\
\hline
100 & 25.00 & 40.0 & 1.000 & 23.28 \\
140 & 3.63 & 275.5 & 0.145 & 3.45  \\
180 & 1.30 & 769.2 & 0.052 & 1.29  \\
220 & 0.61 & 1639.3 & 0.024 & 0.716 \\
260 & 0.34 & 2941.2 & 0.013 & 0.511 \\
300 & 0.21 & 4761.9 & 0.008 & 0.402 \\
\hline
\end{tabular}
\caption{Production run duration, lowest frequency available, $f_0$, trajectory saving frequency, and translational
decorrelation time, $\tau_\mathrm{T}$, from AA simulations, for each temperature $T$.}
\label{tab:durations}
\end{table}

\begin{figure}
\centering
\includegraphics[width=0.8\linewidth]{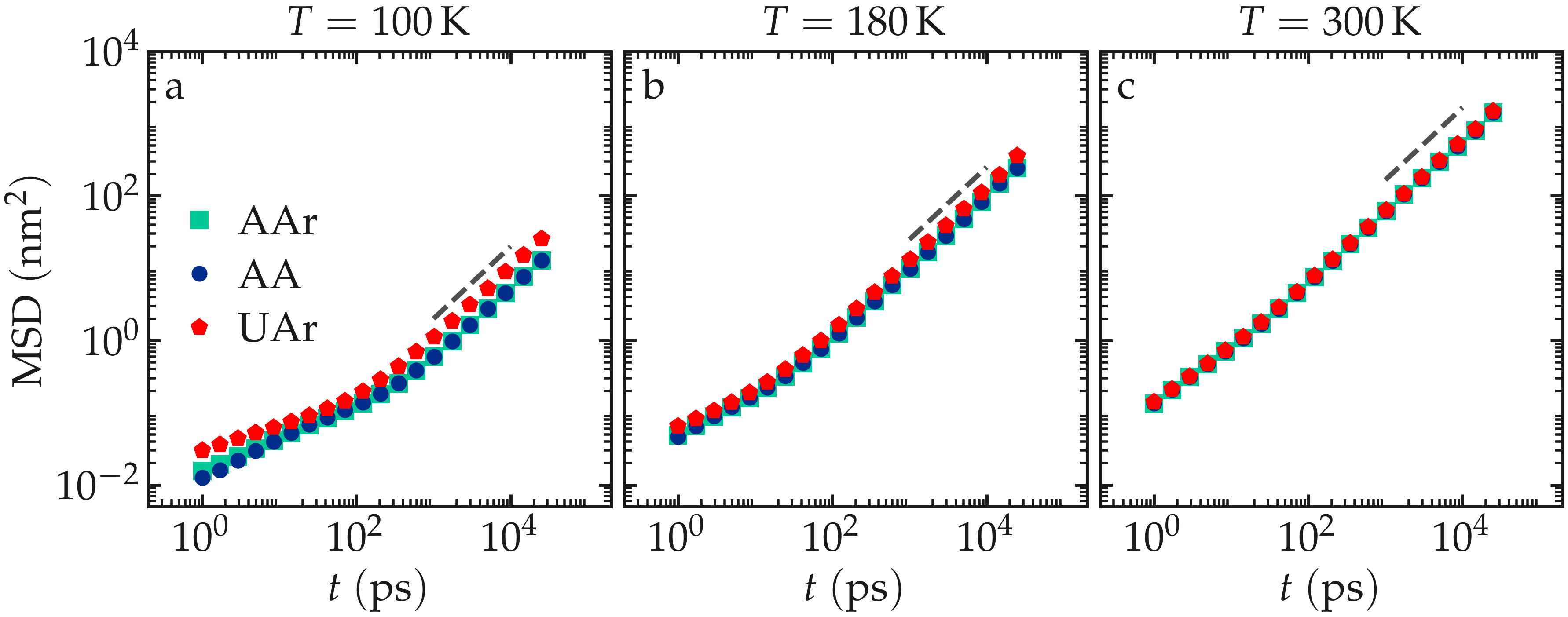}
\caption{Mean square displacement (MSD) at temperatures $T=100$\,K (a), $T=180$\,K (b), and $T=300$\,K (c),
calculated from the positions of the hydrogen atoms for AA (blue disks),
UAr (red pentagons), and AAr (cyan squares) trajectories of liquid propane.
The dashed lines indicate a slope of 1.
}
\label{Fig:MSD}
\end{figure}

\begin{figure}
\centering
\includegraphics[width=0.5\linewidth]{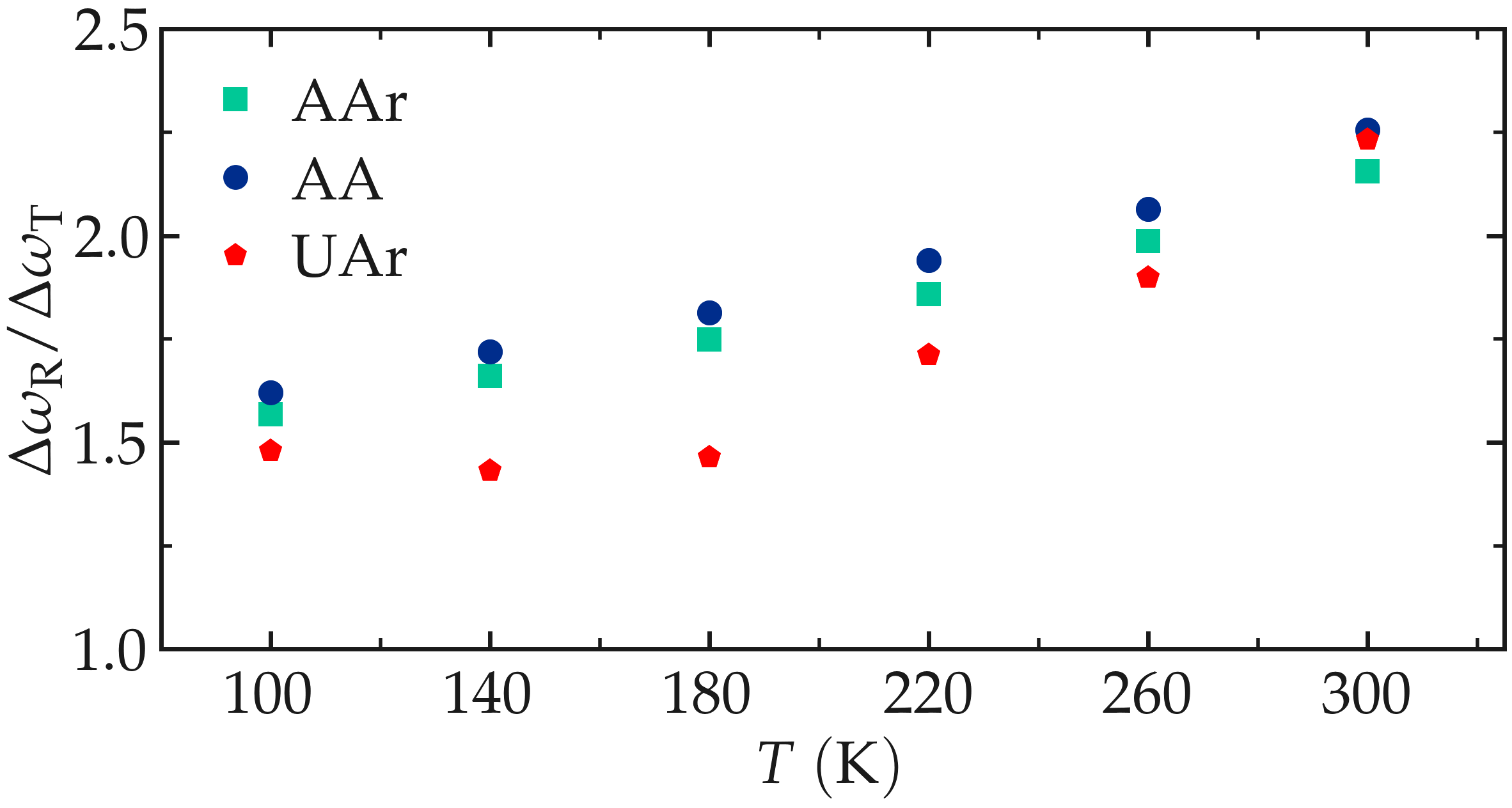}
\caption{
Ratio between the intramolecular linewidth $\Delta \omega_{\text{R}}$ and the
intermolecular linewidth $\Delta \omega_{\text{T}}$ as a function of the temperature $T$ for AA (blue disks), AAr (cyan squares), and UAr (red pentagons) trajectories of liquid propane.}
\label{Fig:ratioDeltaW}
\end{figure}

\begin{figure}
\centering
\includegraphics[width=0.5\linewidth]{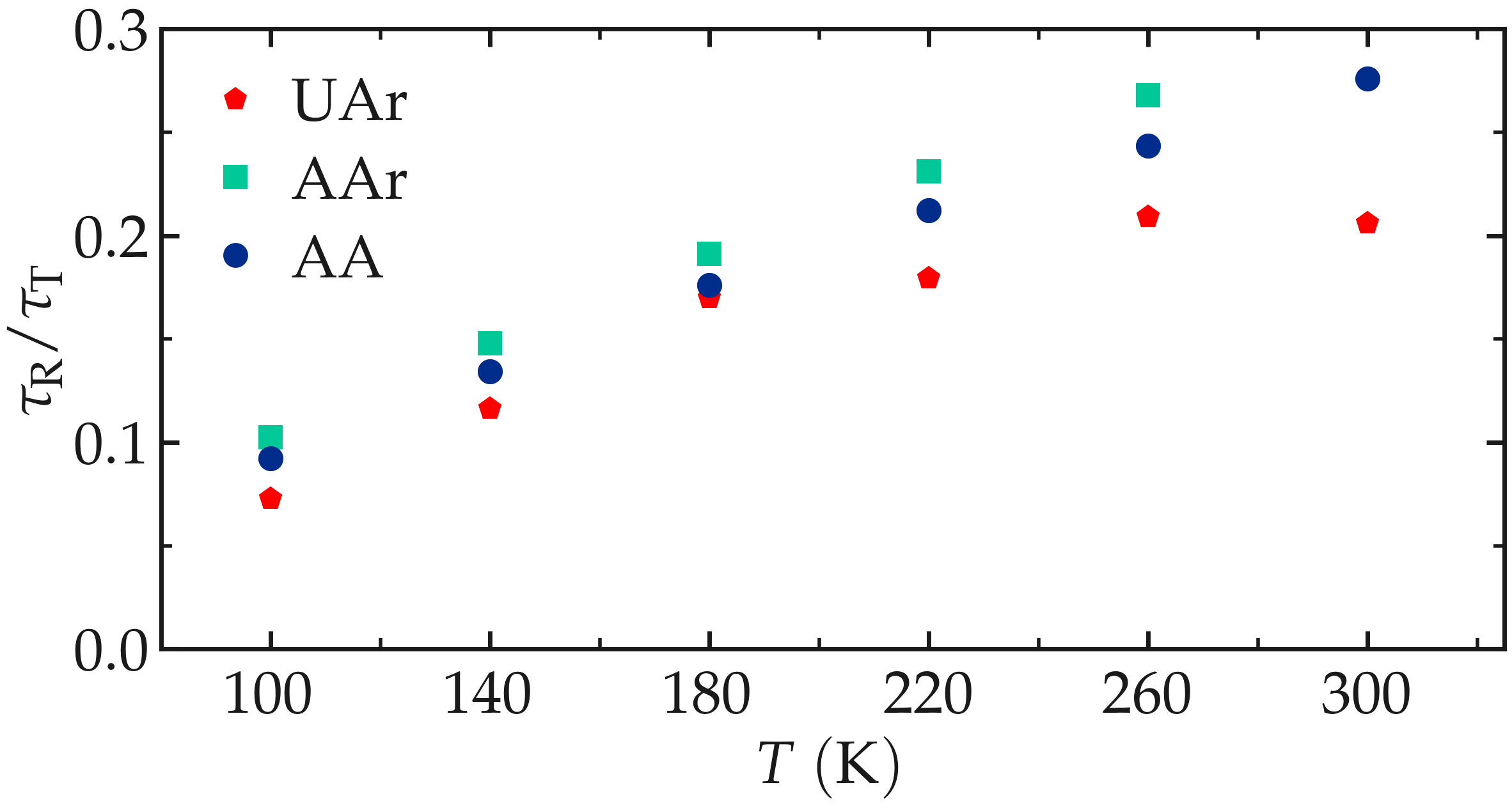}
\caption{Ratio between the intramolecular $\tau_{\text{R}}$ and the
intermolecular $\tau_{\text{T}}$ as a function of the temperature $T$
for AA (blue disks), AAr (cyan squares), and UAr (red pentagons) trajectories of liquid propane.}
\label{Fig:taub}
\end{figure}

\begin{figure}
	\centering
	\includegraphics[width=0.5\linewidth]{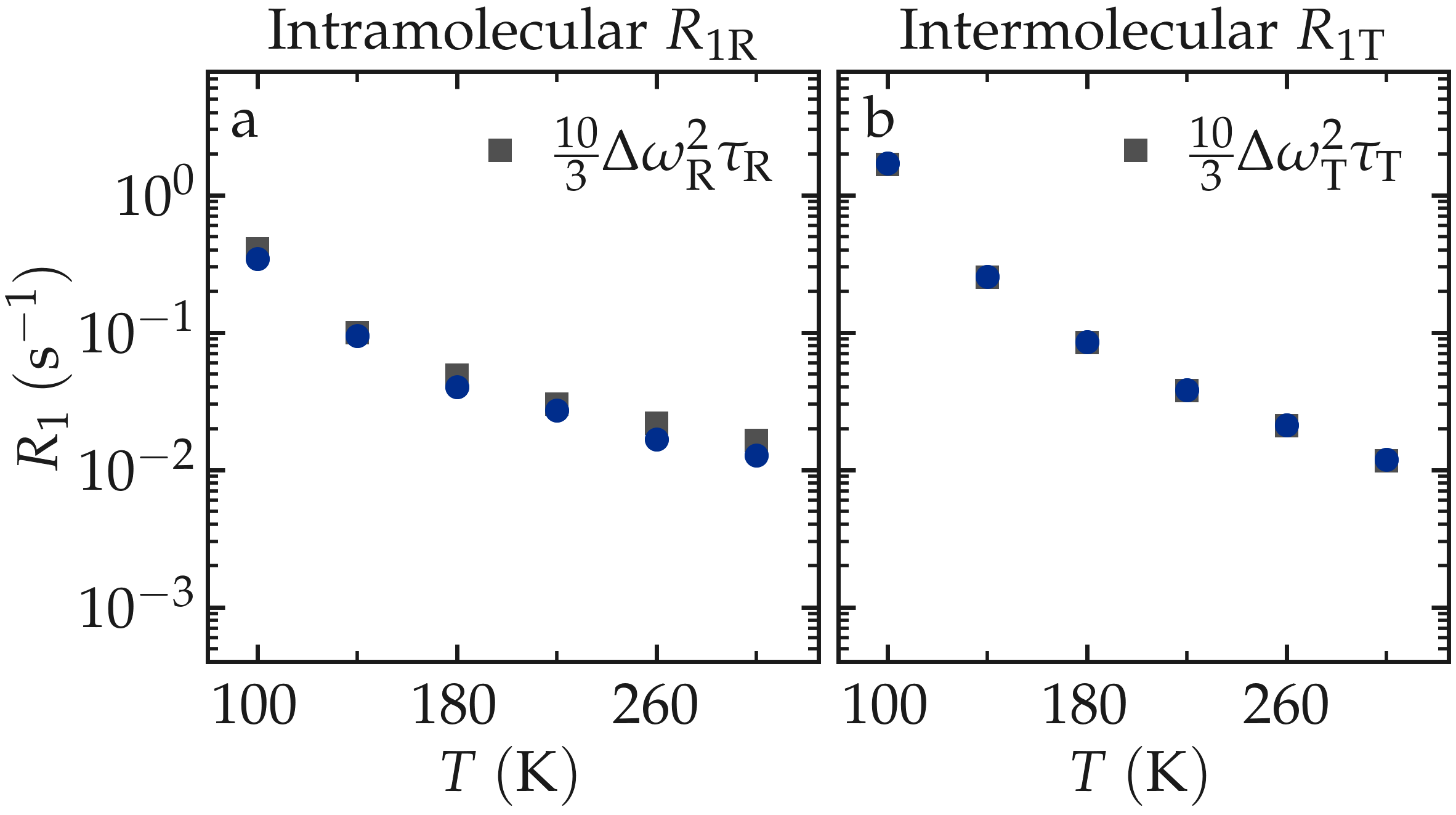}
	\caption{
		Direct measurement (blue disks) of intramolecular $R_\text{1R}$ (a) and intermolecular
		$R_\text{1T}$ (b) compared to the product
        $\frac{10}{3} \Delta \omega^2 \tau$ (gray squares) [Eq.\,\eqref{eq:R1Dwtau}
        from the main text].}
	\label{Fig:comparison}
\end{figure}

\begin{figure}
\centering
\includegraphics[width=0.7\linewidth]{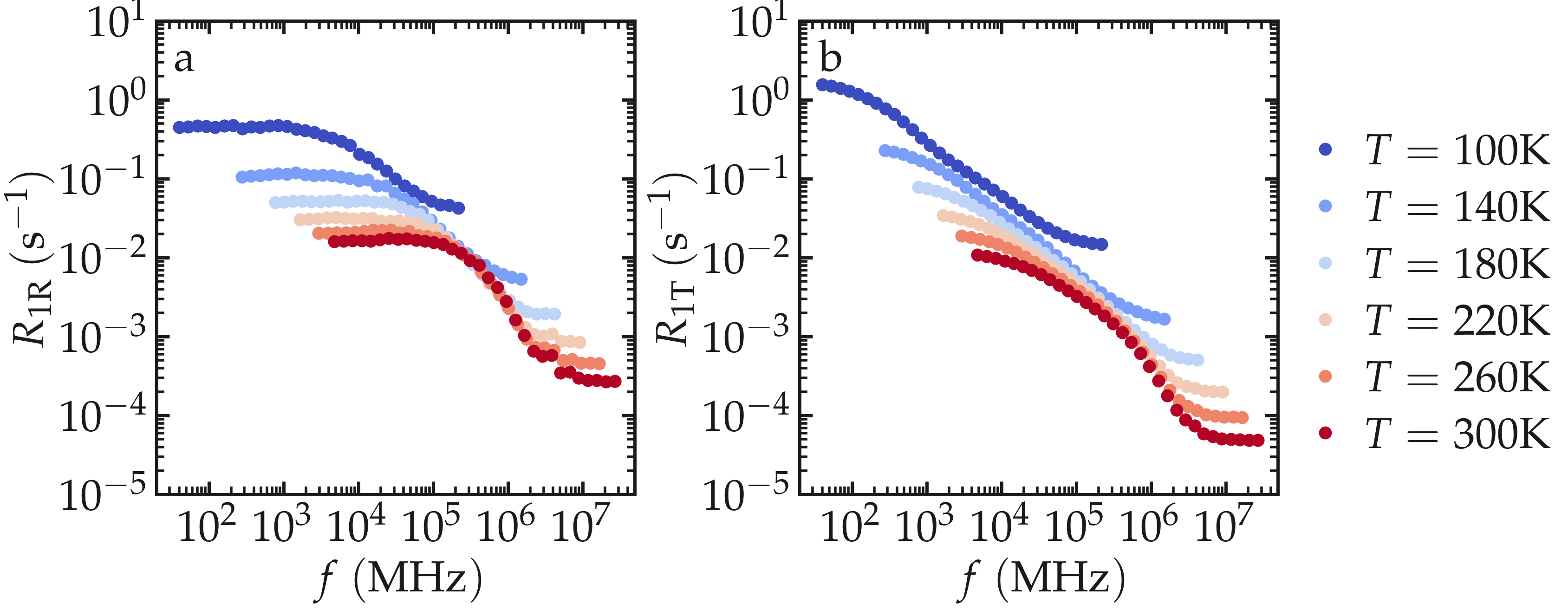}
\caption{Intramolecular (a) and intermolecular (b) NMR relaxation 
rate as a function of the frequency $f$. Results were obtained for all
temperatures, from $T = 100$\,K (blue) to $T = 300$\,K (red).
Results correspond to AA trajectories.}
\label{Fig:spectrum_all}
\end{figure} 

\begin{figure}
\centering
\includegraphics[width=0.55\linewidth]{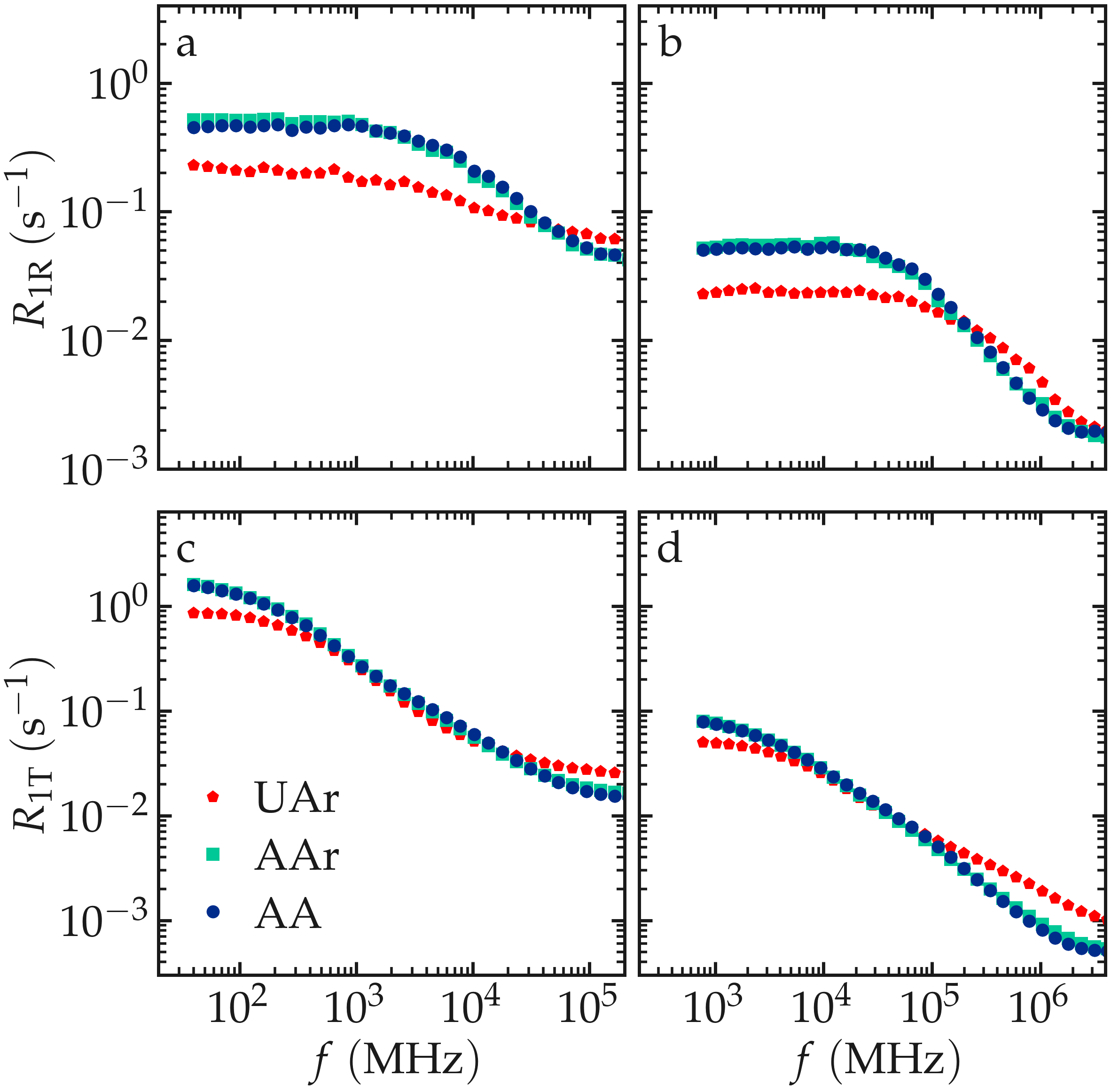}
\caption{Intramolecular (a, b) and intermolecular (c, d) NMR relaxation 
rate as a function of the frequency $f$. Results were obtained for a temperature $T = 100$\,K (a, c)
and $T = 180$\,K (b, d). Results correspond to AA (blue disks), AAr (cyan squares), and
UAr (red pentagons) trajectories.}
\label{Fig:spectrum}
\end{figure}

\begin{figure}
\centering
\includegraphics[width=0.7\linewidth]{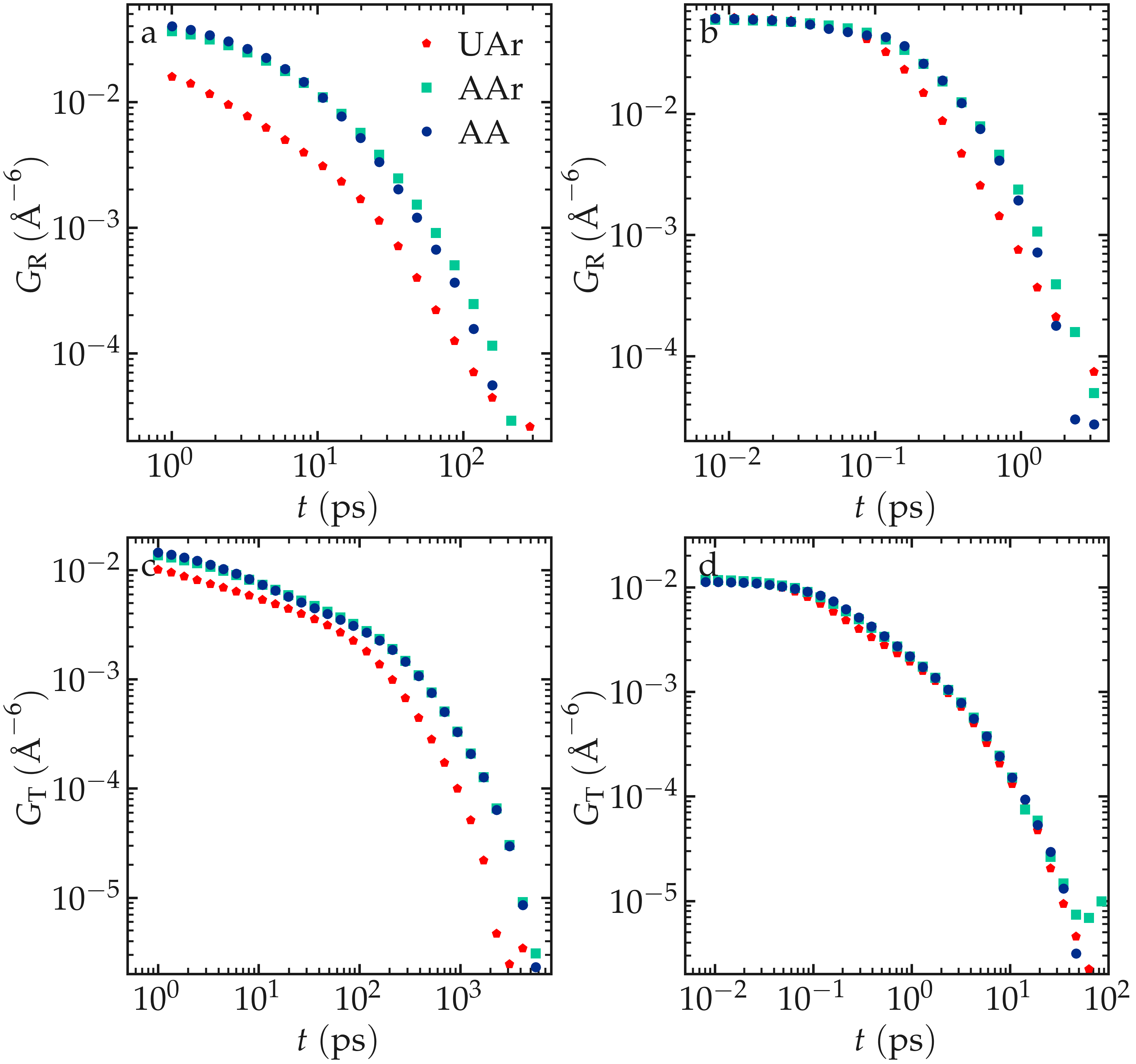}
\caption{a) Intramolecular autocorrelation
function as a function of the time $t$. Results were obtained for
a temperature $T = 100$\,K, and correspond to AA (blue disks), AAr (cyan squares), and
UAr (red pentagons) trajectories.
b) Intramolecular autocorrelation function at $T = 300$\,K.
c) Intermolecular autocorrelation function at $T = 100$\,K.
d) Intermolecular autocorrelation function at $T = 300$\,K.
}
\label{Fig:correlation}
\end{figure}

\begin{figure}
\centering
\includegraphics[width=0.7\linewidth]{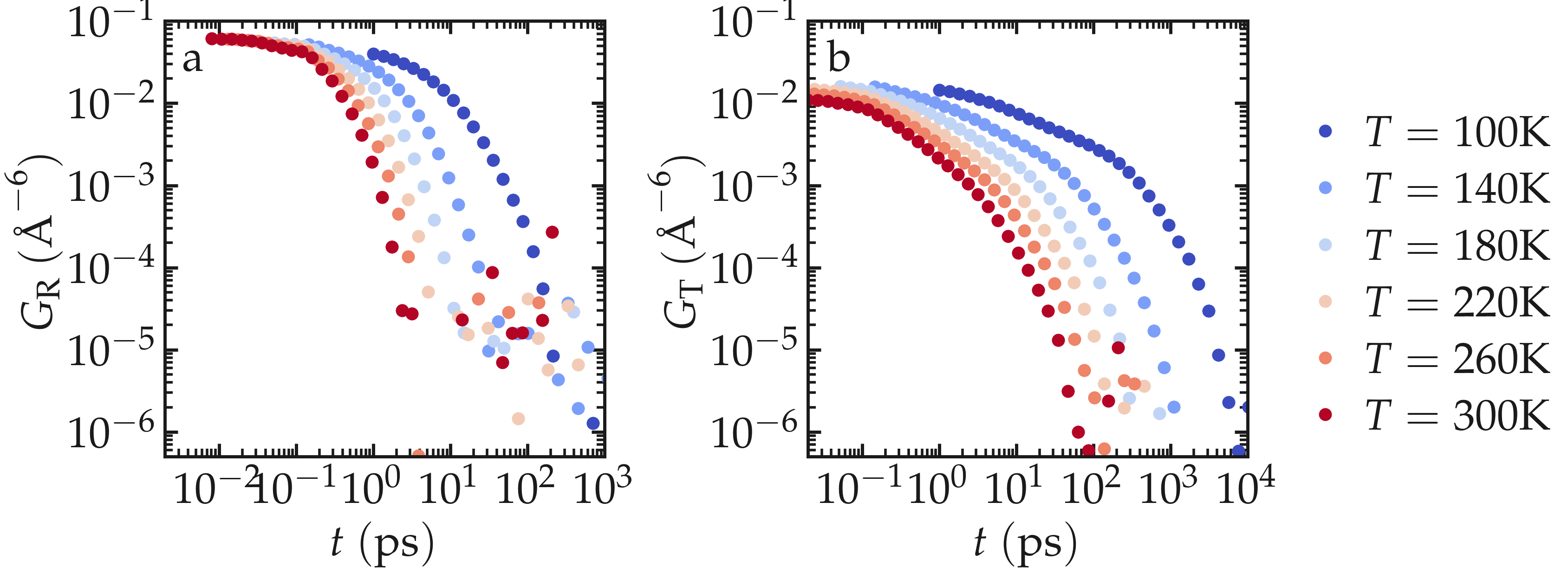}
\caption{Intramolecular (a) and intermolecular (b) autocorrelation
function as a function of the time, $t$. Results were obtained for all
temperature, from $T = 100$\,K (blue) to $T = 300$\,K (red).
Results correspond to AA trajectories.}
\label{Fig:correlation_all}
\end{figure} 

\begin{figure}
\centering
\includegraphics[width=0.3\linewidth]{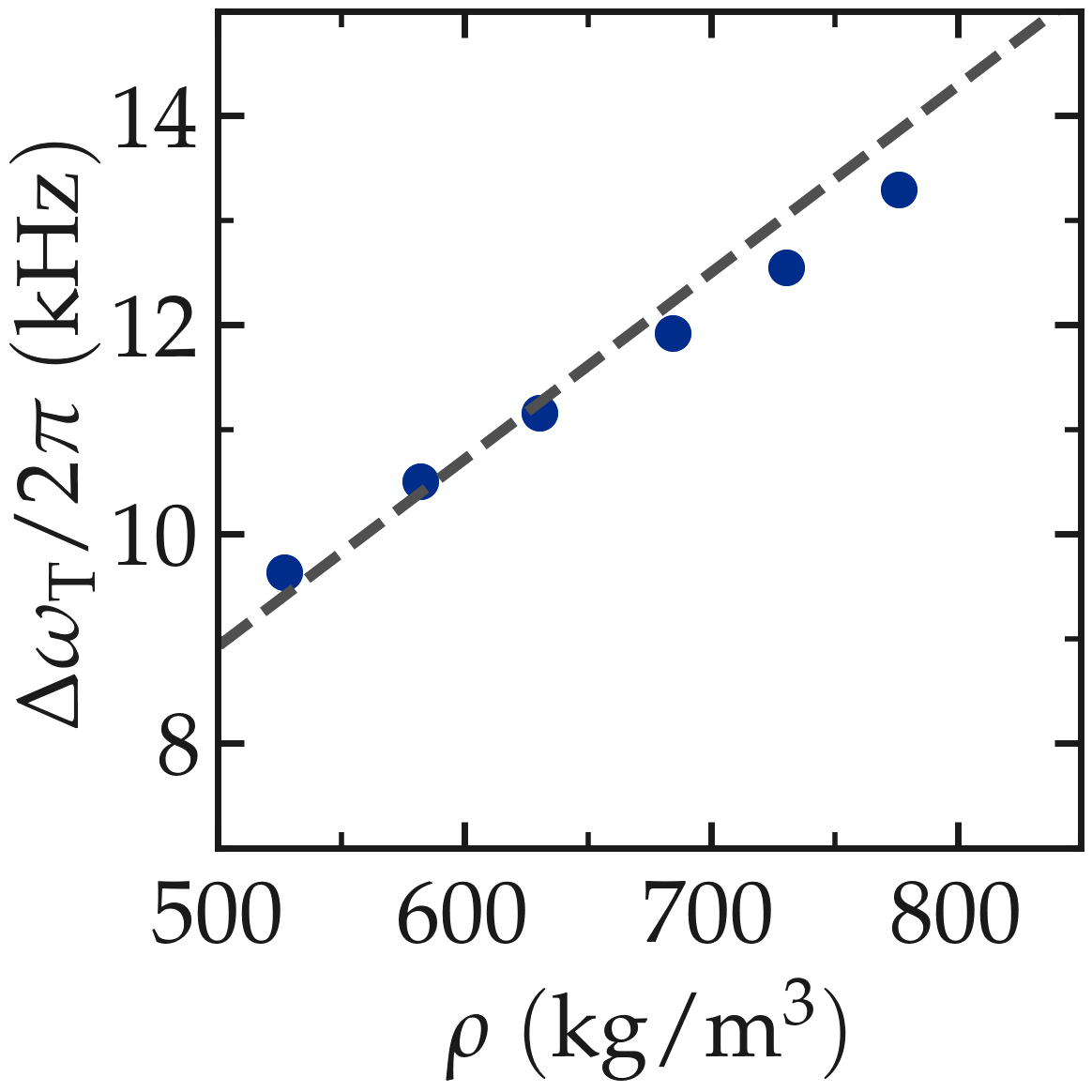}
\caption{Intermolecular linewidth $\Delta \omega_\text{T}$ as a function of the
system density $\rho$ from AA simulation. The dashed line is $\propto \rho$.}
\label{Fig:linear_dependency}
\end{figure} 

\begin{figure}
\centering
\includegraphics[width=0.7\linewidth]{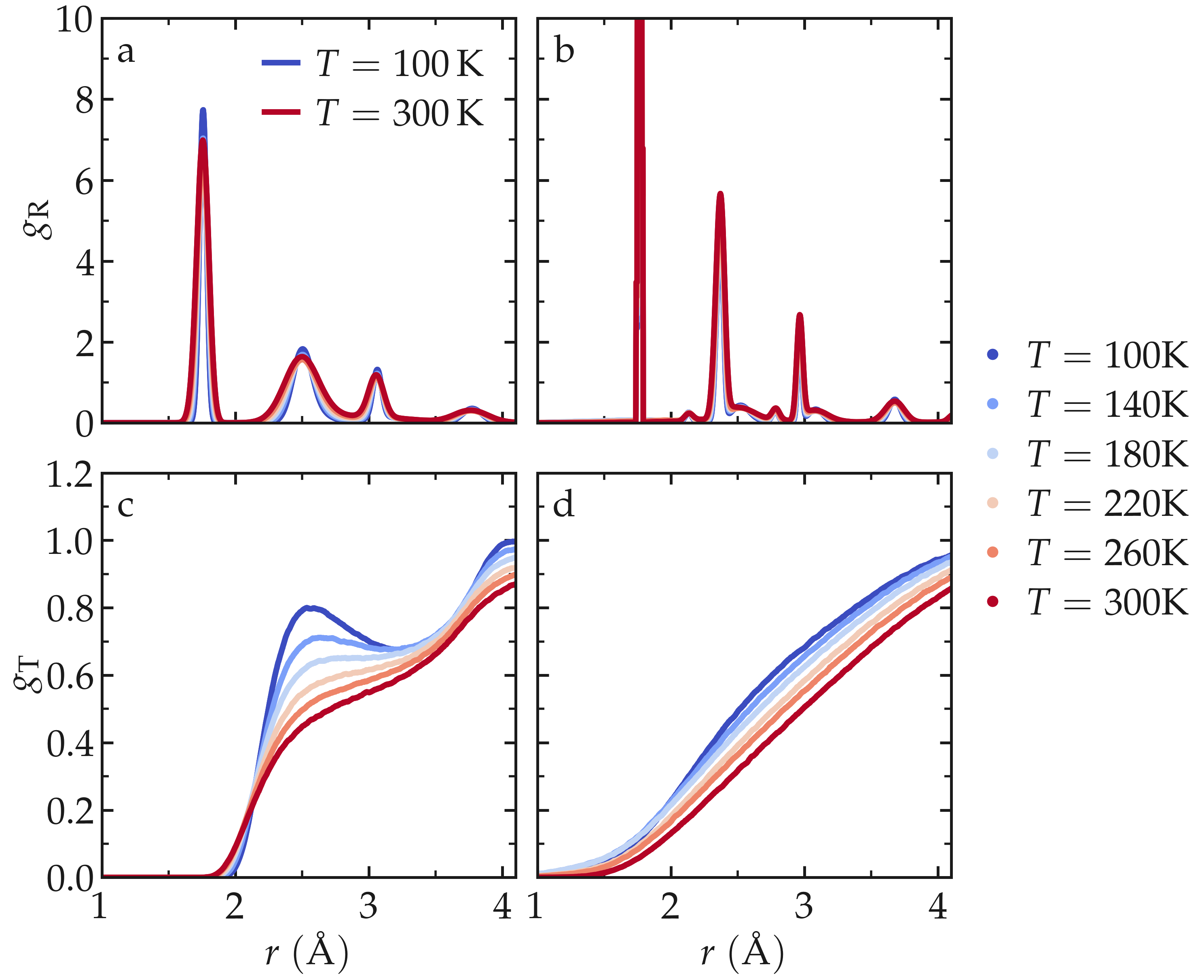}
\caption{
a)~Intramolecular radial distribution (RDF), $g_\text{R}$ function between hydrogen atoms,
$g_\text{R}$, as a function of interatomic distance $r$, calculated from AA
for all temperatures, from $T = 100$\,K (blue) to $T = 300$\,K (red).
b)~Intramolecular RDF, $g_\text{R}$, from UAr for all temperatures.
c)~Intermolecular RDF, $g_\text{T}$, from AA for all temperatures.
d)~Intermolecular RDF, $g_\text{T}$, from UAr for all temperatures.}
\label{Fig:RDFb}
\end{figure}

\begin{figure}
\centering
\includegraphics[width=0.5\linewidth]{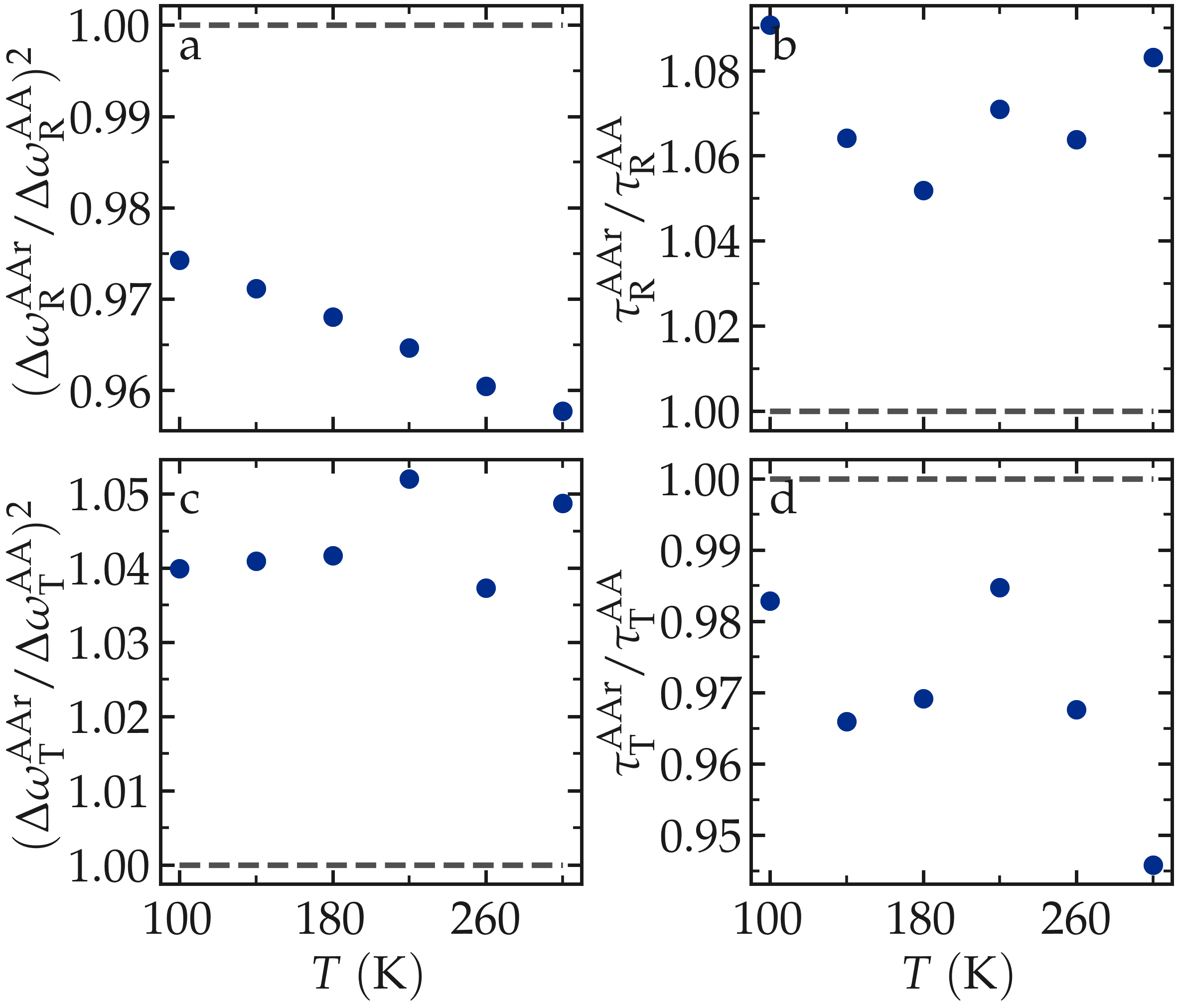}
\caption{
Relative deviations between the reconstructed AAr and original AA trajectories.
a) Squared ratio of the intramolecular linewidth,
$\Delta \omega_{\mathrm R}$, between AAr and AA,
$(\Delta \omega_{\mathrm R}^{\mathrm{AAr}}/\Delta \omega_{\mathrm R}^{\mathrm{AA}})^2$.
The dashed line marks $y = 0$.
b) Ratio of the intramolecular correlation time,
$\tau_{\mathrm R}$, between AAr and AA,
$\tau_{\mathrm R}^{\mathrm{AAr}}/\tau_{\mathrm R}^{\mathrm{AA}}$.
c) Squared ratio of the intermolecular linewidth,
$\Delta \omega_{\mathrm T}$, between AAr and AA,
$(\Delta \omega_{\mathrm T}^{\mathrm{AAr}}/\Delta \omega_{\mathrm T}^{\mathrm{AA}})^2$.
d) Ratio of the intermolecular correlation time,
$\tau_{\mathrm T}$, between AAr and AA,
$\tau_{\mathrm T}^{\mathrm{AAr}}/\tau_{\mathrm T}^{\mathrm{AA}}$.
}
\label{Fig:sensitivity}
\end{figure}

\end{document}